\documentclass[twocolumn]{aastex701}
\usepackage{amsmath}
\usepackage{mathrsfs}
\usepackage{xcolor}
\usepackage{soul} % robust text markup (breaks across lines/columns)
\usepackage[normalem]{ulem}

\usepackage{pdfcomment}

\begin{document}

%\title{Modeling Extreme Geomagnetic Disturbances: May superstorm and November storm Events with SWASTi-MagPIE framework}

%\title{Modeling Extreme Geomagnetic Storms and their Impact using Physics-based Simulation Framework}

\title{Investigating the Impact of Extreme Geomagnetic Storms Using SWASTi-\texttt{MagPIE} Framework}

\author[0009-0009-1842-4083]{Sirsha Nandy}
\affiliation{Department of Astronomy, Astrophysics and Space Engineering, Indian Institute of Technology Indore, Indore 453552, India}
\email{phd2301121003@iiti.ac.in}

\author[0009-0002-9114-5880]{Jithu J. Athalathil}
\affiliation{Department of Astronomy, Astrophysics and Space Engineering, Indian Institute of Technology Indore, Indore 453552, India}
\email{phd2201121002@iiti.ac.in}

\author[0000-0001-5424-0059]{Bhargav Vaidya}
\affiliation{Department of Astronomy, Astrophysics and Space Engineering, Indian Institute of Technology Indore, Indore 453552, India}
\email{bvaidya@iiti.ac.in}

\author[0000-0002-4781-5798]{Aveek Sarkar}
\affiliation{Astronomy and Astrophysics Division, Physical Research Laboratory, Ahmedabad 380009, India}
\email{aveeks@prl.res.in}

\author[0000-0003-2693-5325]{Dibyendu Chakrabarty}
\affiliation{Space and Atmospheric Science Division, Physical Research Laboratory, Ahmedabad 380009, India}
\email{dipu@prl.res.in}

\author[0009-0000-9287-6154]{Abhishek Kumar}
\affiliation{Space and Atmospheric Science Division, Physical Research Laboratory, Ahmedabad 380009, India}
\email{abhishekkumar@prl.res.in}

\begin{abstract}

Data-driven, physics-based modeling of Coronal Mass Ejections from their solar origin to geospace impact is crucial for understanding the Sun-Earth connection. This study evaluates a combined Magnetohydrodynamics (MHD) framework for heliospheric and magnetosphere-ionosphere (MI) modeling. We adopt this framework to study the May 2024 and November 2025 storms, which produced intense geomagnetic disturbances and auroral activity. We perform ensemble simulations using the Space Weather Adaptive SimulaTion Framework (SWASTi), demonstrating the framework’s sensitivity to variations in input CME parameters and leveraging its multi-vantage-point capability. This approach constrains the modeled CME evolution using in situ observations from multiple spacecraft across the inner heliosphere. To capture storm impacts on global magnetospheric dynamics and variations in the morphology and intensity of ionospheric field-aligned currents (FACs), we use the Magnetosphere of Planets with Ionospheric Electrostatics (\texttt{MagPIE}) module. Aditya-L1 observations are translated to the upstream \texttt{MagPIE} boundary using the propagation delay estimated from the best-matching SWASTi ensemble run, while the ensemble spread provides an estimate of the associated timing uncertainty. This combined approach enables assessment of how varying upstream conditions drive ionospheric electrodynamics. We observe significant FAC enhancements during both storms and find evidence of Bursty Bulk Flows (BBFs) that produce periodic modulation of nightside FACs. Because of differences in the pre-existing magnetospheric configuration and incoming solar-wind conditions, BBFs are more prominent during the May storm than during the November storm. These results demonstrate the capability of the combined SWASTi-\texttt{MagPIE} framework to capture extreme geomagnetic-storm dynamics.

\end{abstract}


\section{Introduction}

\label{sec:introduction}
The May G5 superstorm (May~10--12, 2024) stands out as one of the most geoeffective space weather events since the Carrington event in 1859 \citep{NASAEO2024Powerful, USGS2024MayStormDst, Elvidge2025May2024Probability, Clilverd2024SciRepSeismometers}. The storm was triggered by coronal mass ejections (CMEs) originating from active region AR 13664 \citep{Hayakawa2024}. During the event, the solar wind exhibited a prolonged southward Interplanetary Magnetic Field (IMF) $B_z$ reaching up to about -55 nT on 11 May, along with a peak solar wind speed of approximately 1005 km/s on 12 May \citep{Yamazaki2024}.
Similarly, the November storm (Nov.~11--12, 2025) constitutes another G4 severe storm of significant interest for understanding its impacts on the geospace environment \citep{USGS2025SevereNovStorm, NOAASWPC2025G4WatchNov, ESA2025LessonsNovStorm, Pulinets2025}. This event was driven by NOAA active region AR14274, which produced four solar flares and four CMEs with three directed toward Earth \citep{ESA2025LessonsNovStorm}. The maximum CME speed reached $\sim$1500 km/s on 11 November 2025 \citep{ESA2025LessonsNovStorm}. The CME triggered a strong geomagnetic storm that persisted at severe levels for nearly six hours before gradually weakening to moderate conditions \citep{ESA2025LessonsNovStorm, Pulinets2025}.

Studies integrating observations from L1, the ionosphere, and ground-based geomagnetic stations, supported by modeling efforts, have provided a comprehensive understanding of the May 2024 superstorm, from its solar origin to its geospace impacts \citep{2024Gannon, Gannondbdt, 2025FlashdataGannon, 2025GroundmagGannon}. At the heliospheric scale, multi-spacecraft observations and modeling have characterized CME evolution, interplanetary shocks, and particle energization \citep{khuntia2025investigating, TulasiRam2024MayStorm, Weiler2025SubL1, parashar2026evidence}. Continuous L1 IMF measurements and in-situ radiation-belt observations have further enabled detailed investigations of storm-time magnetospheric dynamics and radiation-belt responses \citep{bhanu2024modeling, AdityaL1MAG2024FirstResults, Pandya2019VanAllen, CIRBE2025NewBelts, Ficklin2026CALET}. The associated geospace impacts have also been extensively documented, including auroral expansion to mid- and low latitudes \citep{Grandin2024citizen}, geomagnetically induced currents and power-grid disturbances \citep{Clilverd2025GIC, MacManus2025NZGrid, Wilkerson2026GIC}, and the ionospheric superfountain effect, in which storm-time electric fields drive enhanced upward plasma drift at the magnetic equator, followed by plasma redistribution along geomagnetic field lines toward off-equatorial latitudes. This process modifies the intensity and latitudinal extent of the equatorial ionization anomaly (EIA) \citep{Venugopal2025Superfountain, Zakharenkova2025IonoAnom}. Storm-time thermospheric cooling and composition variations have also been reported \citep{Ranjan2024Overcooling, Mlynczak2024TIRCooling, Evans2024ThermoResponse}. Despite these advances, the connection between the evolving CME structures, short-timescale upstream solar wind variability, and the resulting magnetosphere-ionosphere response remains insufficiently explored. In particular, how these disturbances drive global magnetospheric compression, reconnection-related mesoscale processes such as bursty bulk flows (BBFs), and their associated field-aligned current (FAC) signatures has not been systematically examined within a combined heliospheric-magnetosphere-ionosphere modeling framework.

Heliospheric modeling indicates that the interaction and merger of multiple CMEs enhanced the solar wind dynamic pressure and contributed to the severity of the resulting geomagnetic event \citep{2025MergeCME}.
Widely used and well-established coupled modeling frameworks such as Multiscale Atmosphere-Geospace Environment (MAGE) \citep{Zhang2019, Sorathia2020, Merkin2010, Qian2014, Sorathia2023} have also been applied to simulate heliospheric and magnetospheric dynamics during storm-time conditions. Visualizations from MAGE during the May superstorm show extreme magnetospheric compression, field-line reconfiguration, and plasma circulation, with the magnetopause standoff distance shrinking to $\sim$5 Earth radii under exceptionally high solar wind dynamic pressure\footnote{NASA Scientific Visualization Studio, \textit{Geomagnetic and Atmospheric Response to May 2024 Solar Storm.}  \url{https://svs.gsfc.nasa.gov/5435/}}.
\citet{Brenner2025} carried out a detailed study of momentum and energy transfer from the interplanetary medium to the Magnetosphere-Ionosphere (MI) system under extreme solar wind driving during the May superstorm, using the Space Weather Modeling Framework (SWMF) \citep{2012SWMForiginal} in conjunction with observational measurements of cross-polar cap potential (CPCP). The multi-scale effects of CME-driven disturbances on the geospace environment during the said period have been extensively studied (\citet{Oliveira2025} and references therein).

Compared to observational investigations and space weather impact studies, modeling studies of these events are relatively limited, particularly those employing coupled heliosphere and MI simulations. This study examines the May and November storms from a dual perspective: demonstrating the capabilities of a combined modeling framework while also providing a comparative analysis of their physical impacts. Additionally, we have performed an ensemble study of propagating CME through the heliosphere to constrain the input parameters using multi-vantage point observations. The resulting best-matching solar wind conditions at L1 are then used as boundary conditions to drive the MI coupling model, enabling an assessment of the storms’ impacts on the magnetosphere and ionospheric currents. The paper is organized as follows: Section~\ref{sec:Methodology} describes the methodology and describes the model used in this work, Section~\ref{sec:simulation_parameters} outlines the parameter study, Section~\ref{sec:Results} presents the results for both storms, and Section~\ref{sec:Discussion} discusses the impact of these storms, with conclusions highlighted in Section~\ref{sec:Conclusion}.

\section{Methodology}
\label{sec:Methodology}

The Space Weather Adaptive SimulaTion (SWASTi)\footnote{\url{https://github.com/pravah-iiti/SWASTi}} framework is a three-dimensional, physics-based heliospheric model designed for space-weather analysis and forecasting. It couples a semi-empirical coronal solution with a PLUTO-based MHD heliospheric domain \citep{Mignone2007}, providing a continuous description of the solar wind and transient structures from the lower corona to 2\,AU. Detailed descriptions of the framework can be found in \citet{Mayank2022, Mayank2023, Mayank2025}; here, we summarize only the components relevant to this study.

The ambient solar wind solution in SWASTi is driven by photospheric magnetograms (e.g., GONG\footnote{\url{https://gong.nso.edu/data/magmap/QR/nqs/}}, ADAPT\footnote{\url{https://gong.nso.edu/adapt/maps/gong/}}). The global coronal magnetic field between 1 and 2.5~$R_{\odot}$ is computed using the Potential Field Source Surface (PFSS) model \citep{Altschuler1969, Stansby2020}. To account for the heliospheric current sheet, the PFSS model is coupled with the Schatten Current Sheet (SCS) model \citep{schatten1971current}, which extends the coronal magnetic field into the upper corona while incorporating nonzero currents near the polarity inversion line. This coupling provides a more realistic large-scale magnetic field configuration and improves magnetic field-line tracing. In the default SWASTi configuration \citep{Mayank2022}, the inner boundary of the SCS model coincides with the PFSS source surface (\(R_{\mathrm{scs}} = R_{\mathrm{ss}} = 2.5\,R_{\odot}\)).
The input parameters for the Wang–Sheeley–Arge (WSA) model \citep{Arge2003}, namely, the areal expansion factor of each flux tube and the minimum angular separation between its field-line footpoint and the nearest coronal-hole boundary, are computed using the extrapolated magnetic field configuration. These parameters are subsequently used to estimate the radial solar wind speed at 21.5~$R_{\odot}$ ($\approx 0.1$~AU), providing the inner boundary condition for the heliospheric MHD module. The radial magnetic field at the heliospheric inner boundary (\(21.5\,R_{\odot}\)) is prescribed using the formulation given in Equation (10) of \citet{Mayank2022} (see also Equation (3) of \citet{pomoell2018euhforia}).
% , which incorporates the coronal magnetic field obtained from the PFSS–SCS models and the WSA-derived radial solar wind speed.
 The toroidal magnetic field is calculated using the Parker spiral approximation. These values serve as input for the heliospheric MHD module, which solves the ideal MHD equations using the PLUTO code \citep{Mignone2007}.
These MHD simulations are carried out on a three-dimensional spherical grid that extends from 0.1\,AU to 2.1\,AU in the radial direction, $\pm 60^{\circ}$ in the latitudinal direction, and a full $2\pi$ radians in the azimuthal direction \citep{Mayank2022}. The grid consists of 150 cells in the radial direction and an angular resolution of $2^{\circ}$ in both the latitudinal and azimuthal directions.
Initially, the MHD domain is filled with arbitrary fluid parameters, which get eventually washed out and replaced by the data-driven inputs at the inner boundary of 0.1\,AU.

Coronal mass ejections are incorporated at the 0.1~AU boundary, where the CME structure overwrites the underlying ambient solar wind solution. The CME is represented by a croissant-like FRi3D magnetic flux-rope geometry, anchored to the Sun and characterized by uniform density ($\rho_{\mathrm{CME}}$) and temperature ($T_{\mathrm{CME}}$), with the CME velocity defined by the local toroidal speed of the FRi3D structure\citep{Isavnin2016, maharana_updates_2023}. For observationally constrained simulations, the geometric and kinematic CME parameters including the eruption time, source location, half angular width ($\phi_{\mathrm{hw}}$), and CME speed, are taken from NASA's DONKI database\footnote{\url{https://ccmc.gsfc.nasa.gov/tools/DONKI/}} developed at
the Community Coordinated Modeling Center\footnote{\url{ccmc.gsfc.nasa.gov.}}
(see Table~\ref{tab:cme_parameters}). These values define a self-similarly expanding structure that progressively replaces the ambient solar-wind solution as the CME enters the simulation domain.

\begin{deluxetable*}{cccccccccc}
\tabletypesize{\footnotesize}
\label{tab:cme_parameters}
\tablecaption{Summary of simulation parameters for the two CME-driven solar wind disturbances analyzed in this study. For each storm, the table lists the input CME characteristics used in the heliospheric propagation model, including onset time, speed, source region latitude and longitude, and angular half-width.}
\tablehead{
\colhead{CME} &
\colhead{$T_{\rm onset}$} &
\colhead{Time at 21.5 $R_{\odot}$} &
\colhead{Lon} &
\colhead{Lat} &
\colhead{$V_{\rm CME}$} &
\colhead{$\rho_{\rm CME}$} &
\colhead{$\phi_{\rm hw}$} &
\colhead{Arrival Time} &
\colhead{Arrival delay SWASTi}\\
\colhead{} &
\colhead{} &
\colhead{} &
\colhead{(deg)} &
\colhead{(deg)} &
\colhead{(km s$^{-1}$)} &
\colhead{($10^{-19}$ kg m$^{-3}$)} &
\colhead{(deg)} &
\colhead{}& 
\colhead{(hrs)}
}

\startdata
\multicolumn{10}{c}{\textbf{May superstorm}} \\[3pt]
1 & 2024-05-08 05:36 & 2024-05-08 09:30 & 9.0   & $-7.0$ & 870  & 15 & 43 & 2024-05-10 16:36& 6.15   \\
2 & 2024-05-08 12:24 & 2024-05-08 16:58 & 3.0   & $-5.0$ & 776  & 20 & 45 & 2024-05-10 16:36 & 6.15 \\
3 & 2024-05-08 19:12 & 2024-05-08 23:27 & $-23.0$ &  3.0  & 828  & 20 & 38 & 2024-05-10   16:36 &  6.15  \\
4 & 2024-05-09 18:23 & 2024-05-09 20:27 & 12.0  & $-5.0$ & 1236 & 10 & 45 & 2024-05-11 20:30 &  -5.08 \\
5 & 2024-05-10 07:12 & 2024-05-10 10:35 & 31.0  & $-2.0$ & 1018 & 20 & 41 & 2024-05-12 08:55 & -0.25 \\
6 & 2024-05-11 01:36 & 2024-05-11 04:22 & 51.0  &  0.0   & 1263 & 20 & 51 & -- & -- \\[6pt]
\multicolumn{10}{c}{\textbf{November Storm}} \\[3pt]
1 & 2025-11-10 09:36 & 2025-11-10 11:42 & 19 & 8  & 1298 & 20 & 33 & 2025-11-11 22:11 & 7.82  \\
2 & 2025-11-11 10:23 & 2025-11-11 11:54 & 22 & 24 & 1856 & 05 & 45 & 2025-11-12 18:52 &  4.88  \\
\enddata
\end{deluxetable*}

During the simulation, we extract plasma parameters (bulk velocity, ion density, and magnetic field) at the Sun-Earth L1 point and at the position of satellite missions like Solar Orbiter, STEREO-A, and Parker Solar Probe (PSP). For this, we use the spacecraft ephemerides obtained using the Solar-MACH tool \citep{gieseler2023solarmach}. The model-driven time series of plasma properties at each vantage point is compared with in-situ observations to evaluate the performance of both the background solar-wind solution and the CME-driven heliospheric evolution.

Magnetosphere of Planets with Ionospheric Electrostatics (\texttt{MagPIE}) models the interaction of heliospheric solar wind with the planetary dipole field in an MHD framework.
% FACs computed at the inner boundary (3.5 \(R_E\)) are mapped to the ionosphere (1.05 \(R_E\)), where the electrostatic potential is solved using constant conductances. The resulting electric field is fed back into the MHD domain as a drift velocity, enabling two-way MI coupling.}
The \texttt{MagPIE} simulations span approximately 3.5 hours around the CME arrival. As the best-matching SWASTi ensemble runs for the events considered (see Tables \ref{tab:ea_metrics} and  \ref{tab:ea_metrics_2}) exhibit CME arrival-time delays of ($\gtrsim 3.5$) hours, the complete SWASTi solar wind time series cannot be used directly to drive \texttt{MagPIE}. 
Additionally, with the typical peak speed between 600 and 700 \(\mathrm {km s^ {-1}} \), a simulation time interval of 3.5 hours corresponds to 0.06 AU. Variations within these length scales have to be captured for insertion as input boundary conditions for \texttt{MagPIE}. Such a length scale is only covered by about 5 grid cells in SWASTi (near L1), which smooths the small-scale variations, resulting only in large-scale trends. Considering these aspects, only the peak propagation velocity from the best ensemble run is used to estimate the solar wind transit time. The temporal variations in the upstream solar wind are prescribed using in situ observations from Aditya-L1\footnote{\url{https://pradan1.issdc.gov.in/al1/}}\citep{Janardhan2017}. Specifically, the bulk speed and proton density are obtained from the SWIS payload \citep{Goyal2018}, while the magnetic field components are taken from the MAG payload \citep{Yadav2025}.
The high-cadence Aditya-L1 measurements enable a realistic representation of the rapidly varying solar wind conditions that drive magnetospheric dynamics. Since these boundary conditions must be imposed at the outer \texttt{MagPIE} boundary located \(50\, R_E\) upstream of Earth, the corresponding propagation delay is estimated using the peak velocity from the best-matching SWASTi ensemble run, thereby linking the heliospheric and magnetospheric simulations.

% takes for  inner boundary To generate the solar wind inputs at the \texttt{MagPIE} solar wind inflow boundary, \aveek{we use in-situ measurements from Aditya~L1}\stn{for Bhargav:I have a little problem there, why can't we say, we are using the values provided by the SWASTi simulation, otherwise it is not integrated.} . 

The solar wind parameters at L1, including the magnetic field components ($B_x(t)$, $B_y(t)$, $B_z(t)$), proton number density ($\mathrm{n}(t)$), and solar wind speed ($V(t)$), are fitted using smooth analytic profiles consisting of a sigmoid baseline and two Gaussian transients (see Figures~\ref{fig: Input May} and \ref{fig: Input Nov}) as shown below.
\begin{align}
Q(t) &= Q_{\min} + \frac{Q_{\max} - Q_{\min}}{1 + \exp[-k(t - t_{0})]} \nonumber \\
     &\quad + A_1 \exp\left[-\frac{(t - \mu_1)^2}{2\sigma_1^2}\right]
     + A_2 \exp\left[-\frac{(t - \mu_2)^2}{2\sigma_2^2}\right].
     \label{eq:sigmoid_gaussian}
\end{align}

Here, $Q(t)$ represents any of the above solar wind quantities. The first two terms define a smooth sigmoid baseline, where $Q_{\min}$ and $Q_{\max}$ represent the lower and upper asymptotic levels, respectively. The parameter $t_0$ specifies the midpoint of the transition, while $k$ controls its steepness. The last two terms represent localized Gaussian transients, each characterized by an amplitude $A$, center time $\mu$, and width $\sigma$. For the May superstorm, the observed solar wind speed exhibits a smooth monotonic evolution with only minor fluctuations. $V(t)$ is therefore fitted using only the sigmoid component, without the Gaussian transient terms.

% We use a sigmoid baseline combined with two Gaussian transients to capture localized variations:
% \begin{align}
%     Q(t) &= Q_{\min} + \frac{Q_{\max} - Q_{\min}}{1 + \exp[-k(t - t_{0})]} \nonumber \\
%          &\quad + A_1 \exp\left[-\frac{(t - \mu_1)^2}{2\sigma_1^2}\right]
%          + A_2 \exp\left[-\frac{(t - \mu_2)^2}{2\sigma_2^2}\right].
%          \label{eq:sigmoid_gaussian}
% \end{align}

% where $Q(t)$ represents $B_x(t)$, $B_y(t)$, $B_z(t)$, $\rm{n}(t)$, or $V(t)$; the first two terms is the sigmoid component and the latter two are Gaussian features with amplitudes $A_i$, centers $\mu_i$, and widths $\sigma_i$. \aveek{The previous sentence is not very clear to me}For the May superstorm, we adopt a purely sigmoid representation for the $V(t)$. The data show only minor fluctuations, and therefore, the inclusion of Gaussian transients does not provide any additional improvement to the fit.

These fitted profiles ensure a continuous temporal variation of the solar wind inputs supplied to \texttt{MagPIE} and are shown by the green curves in Figure \ref{fig: Input May} and \ref{fig: Input Nov}. The offset in time seen between the fit to the observed parameters at L1 (shown as red curves in the above figures) and the input green curves is the delay for the solar wind to propagate from L1 to the inner boundary of \texttt{MagPIE}. This time delay is computed using the distance between the L1 and the inner boundary and the maximum solar wind velocity observed during the \texttt{MagPIE} simulation runtime. (see sections 3.1 and 3.2).
\begin{figure*}
    \centering
    \includegraphics[width=1\linewidth]{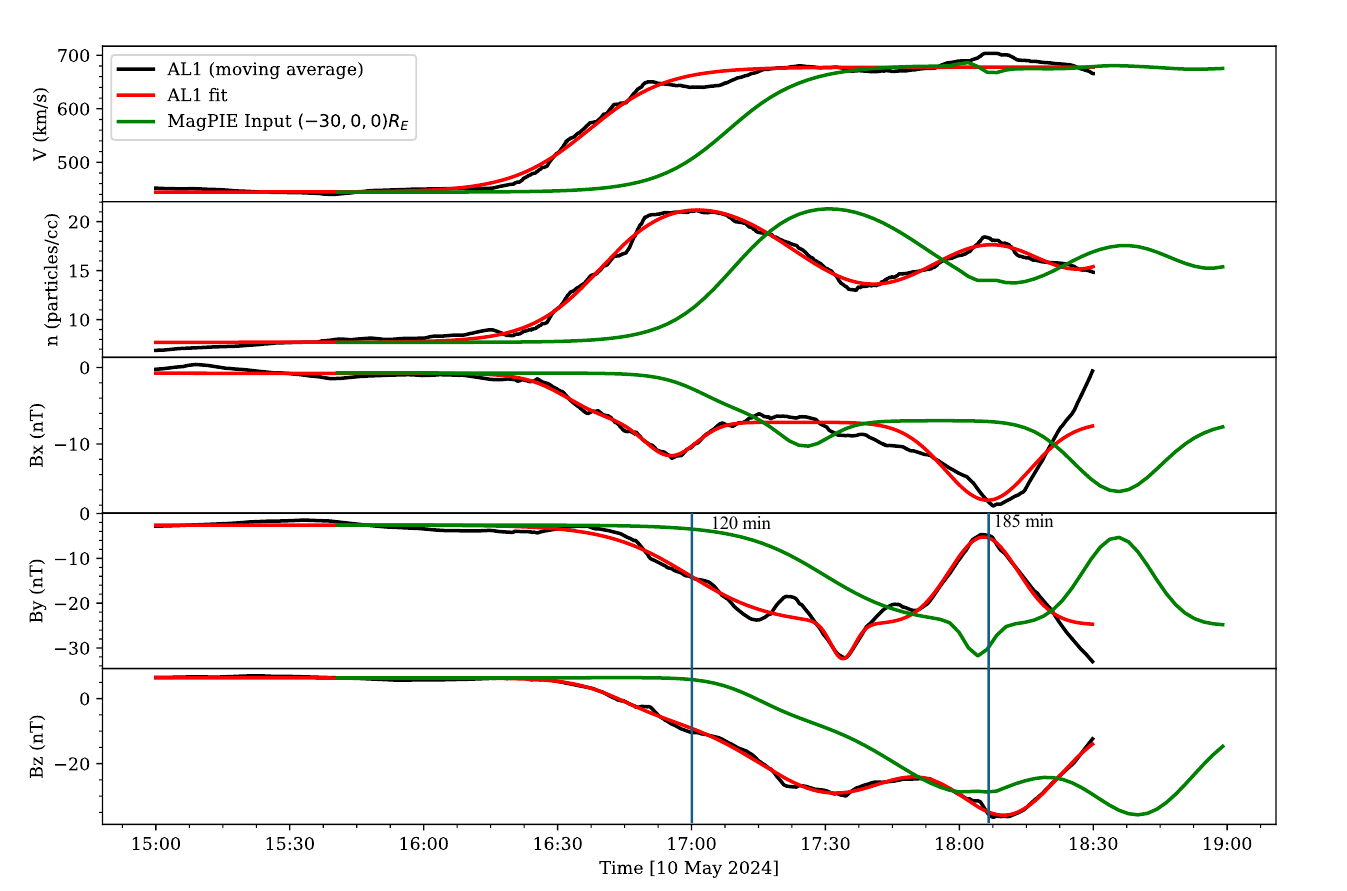}
    \caption{Comparison of the Aditya~L1 solar wind observations, their fitted profiles, and the corresponding \texttt{MagPIE} simulation inputs for 10 May 2024. The Aditya~L1 data, shown in black, represent the moving–average time series, while the red curves denote the fitted profiles obtained using the procedure described in the Section~\ref{sec:Methodology}. These fitted profiles were used as solar wind inputs to \texttt{MagPIE}. The \texttt{MagPIE} input (green) is time–shifted to account for the propagation delay from L1 to the simulation upstream boundary located at $50\,R_E$. The green curves shown here represent the solar wind parameters at the \texttt{MagPIE} point $(-30, 0, 0)\,R_E$, i.e., upstream along the Sun-Earth line. The solar wind structures seen here subsequently propagate further into the simulation domain and drive the magnetospheric response. The vertical lines in bottom two panels mark the key timings when FACs show significant changes (Section 4.1).}

    \label{fig: Input May}
\end{figure*}

\begin{figure*}
    \centering
    \includegraphics[width=1\linewidth]{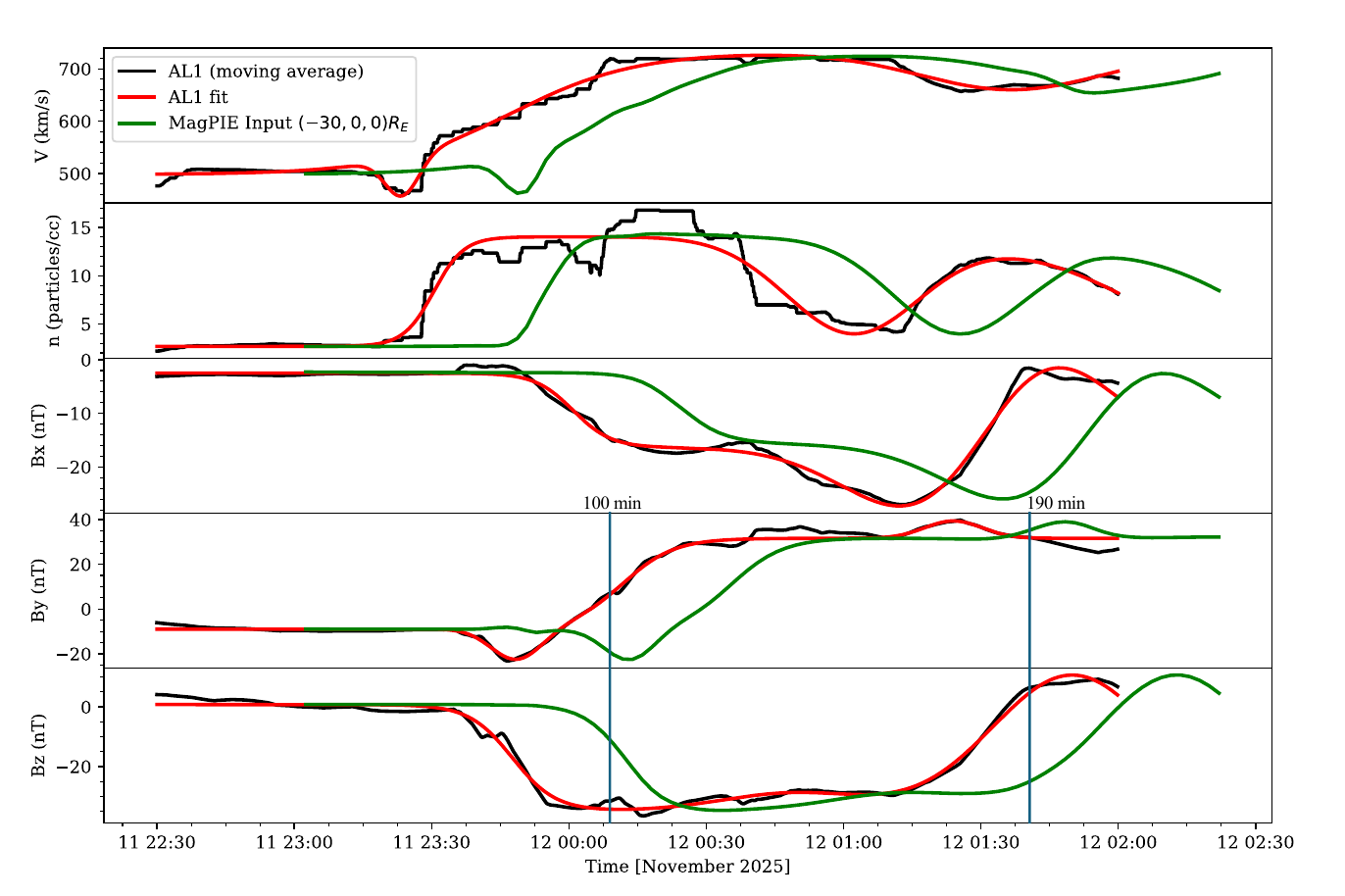}
    \caption{The \texttt{MagPIE} input for the November event. The Aditya~L1 moving–average observations are shown in black, the red curves represent the fitted profiles obtained using the Methodology described in Section~\ref{sec:Methodology}, and the green curves show the corresponding time-shifted \texttt{MagPIE} upstream inputs. The green traces denote the solar wind parameters at the \texttt{MagPIE} point $(-30,0,0)\,R_E$ along the Sun-Earth line. These upstream conditions subsequently propagate further through the simulation domain and drive the magnetospheric dynamics for this event. The vertical lines in bottom two panels mark the key timings when FACs show significant changes (Section 4.2).}

    \label{fig: Input Nov}
\end{figure*}

The \texttt{MagPIE} simulations account for coupling between magnetosphere and ionosphere.  To drive an ionospheric model following the method of \citet{goodman1995}, we quantify the FACs, $J_{\parallel}$, at the MHD inner boundary (IB) located at $r = 3.5\,R_E$.
The IB is placed above the ionosphere to avoid the very small time steps that would otherwise be required in regions of strong dipole magnetic fields, where Alfvén speeds are high. The ionospheric model then returns the electric potential-driven drift velocities at the IB surface, completing a two-way coupling with the global MHD simulation.

The ionosphere is represented as a conducting thin shell at $1.05\,R_E$, and \texttt{MagPIE} solves the ionospheric current continuity equation over 
high-latitude regions poleward of $33.2^\circ$ colatitude in both hemispheres. The high-latitude ionospheric potential $\psi$, primarily controlled by the 
FACs are obtained from the ionospheric Ohm’s law:

\begin{equation}
    \nabla_{\perp} \cdot 
    \begin{pmatrix}
        \cfrac{\Sigma_p}{\cos^2 \varepsilon} & -\cfrac{\Sigma_H}{\cos \varepsilon} \\[10pt]
        \cfrac{\Sigma_H}{\cos \varepsilon} & \Sigma_p
    \end{pmatrix}
    \cdot \nabla_{\perp} \psi = J_{\parallel} \cos \varepsilon
\end{equation}

where $\Sigma_P$, $\Sigma_H$, and $\varepsilon$ denote the Pedersen
conductance, Hall conductance, and dip angle, respectively. The resulting 
potential is used to update drift velocities at the IB via 
$\mathbf{v}_{IB} = \nabla \psi \times \mathbf{B}$. 

The thin shell is discretized using a $48 \times 192$ uniform grid in 
$(\theta, \phi)$, with conductances set to 7 and 12 mhos for $\Sigma_P$ and 
$\Sigma_H$, respectively. The MI coupling is updated 
every $\sim150$ seconds, and the governing equation is solved using the GMRES algorithm.

The subsolar magnetopause standoff distance is identified from the \texttt{MagPIE} simulation by using the current density enhancement associated with the boundary between the shocked solar wind and the planetary magnetic field. For each $(y,z)$ position near the subsolar region, the current density profile is obtained from the curl of magnetic field. The magnetopause is then taken to be the surface where the current density reaches its maximum. To obtain a single representative subsolar magnetopause standoff distance, the maximum of these identified grids is extracted within the narrow region $-0.5 \le y \le 0.5$ and $-0.5 \le z \le 0.5$ (in $ \mathrm{R}_\mathrm{E}$), ensuring that the estimate reflects the magnetopause in the immediate subsolar vicinity. Additionally, we compare the simulation derived magnetopause distance with the empirical \cite{Shue1998} model given by
\begin{equation}
    r_{0} \;=\; \left[\,10.22 + 1.29\,\tanh\bigl(0.184\,(B_{z} + 8.14)\bigr)\,\right]\,P_{\mathrm{dyn}}^{-\frac{1}{6.6}},
\end{equation}
where $r_0$ is the magnetopause standoff distance in $ \mathrm{R}_\mathrm{E}$, $B_z$ is the IMF north-south component, and $P_{\mathrm{dyn}}$ is the solar wind dynamic pressure. To ensure a direct comparison with the simulation results, the empirically derived magnetopause estimations are shifted by the same propagation delay applied to the upstream solar-wind conditions. 

\section{Simulation parameters}
\label{sec:simulation_parameters}

In this section, we present the simulation parameters specific for the two events analyzed in this study.

\subsection{The May superstorm}

The simulation uses GONG (CR 2284) synoptic magnetogram as the observational input for the background solar wind model. Using magnetograms, the PFSS and WSA models are employed to prescribe the solar wind boundary conditions at the inner MHD boundary located at 0.1 AU. The fast solar wind (650 km/s) is initialized with a plasma number density of \(200 \, \mathrm{cm^{-3}}\) and a magnetic field strength of \(300\,\mathrm{nT}\), while the thermal pressure is held constant at \(6\,\mathrm{nPa}\). The meridional and azimuthal velocity components are assumed to be zero at 0.1 AU. Further details, including the functional forms of the plasma number density and the magnetic field components, are provided in Section 2.2 of \citet{Mayank2022}. The CME parameters are obtained from the DONKI catalog, including the eruption longitude and latitude, angular half-width, and propagation speed. All parameters used in the simulation are summarized in Table~\ref{tab:cme_parameters}. The CME magnetic configuration was specified using magnetic flux = $5\times10^{12}$~Wb, twist parameter = 2, chirality = $-1$, and polarity = $-1$. The flux-rope orientation was prescribed with tilt angle = $0^{\circ}$, pancaking = 0.6 and flattening = 0.5. To investigate parameter sensitivity, we performed an ensemble study by varying the CME speed and density for CME1, CME2, and CME3. These additional simulations were carried out with density and velocity perturbed in the range of $\pm 20\%$ and $\pm 10\%$ respectively. Thus, a total of 15 simulations were performed for the event, including the reference run. The statistics obtained from these simulations are presented in Appendix~\ref{app:Sigma}.

To prescribe the time-dependent solar wind conditions at the solar wind inflow boundary for the \texttt{MagPIE} simulation, we use the analytic profiles described in Section~\ref{sec:Methodology}. The in-situ measurements from Aditya~L1, taken over the interval 2025-05-10 15:00 to 18:30, are converted into smooth time series using the sigmoid and Gaussian fit functions defined in Equation \ref{eq:sigmoid_gaussian}. These fitted profiles provide continuous representations of the bulk speed, proton density, and magnetic-field components (see Figure~\ref{fig: Input May}). The corresponding fit parameters used for the May superstorm are listed in  Appendix Table~\ref{tab:fit_params}. The start time for \texttt{MagPIE} simulation is determined by estimating the propagation delay from L1
($-235\,R_{\mathrm{E}}$) to the MHD boundary at $-50\,R_{\mathrm{E}}$. The delay is calculated by assuming a constant solar wind translation speed obtained from the best-matching SWASTi ensemble run, denoted by \(v_d^{May}\). The simulation start time is then determined by adding a propagation delay, \(t_{\mathrm{delay}}^{May} = \frac{185\,R_E}{v_d^{May}}\), to the CME shock arrival time observed at L1. Quantifying the uncertainty in this propagation delay is particularly important for extending the framework from hindcasting toward forecasting applications, where L1 observations may not be available in advance. For this event, this uncertainty was calculated from the propagation delays associated with the highest and lowest peak speeds in the SWASTi ensemble (see Table \ref{tab:ea_metrics}), providing an estimate of the timing uncertainty expected in a forecasting scenario.

% Based on this estimate, the simulation start time is set to 2025-05-10 15:28.

\subsection{The November storm}

We use the ADAPT synoptic map (11 November 2025 06:00) as the input magnetogram. The solar wind parameters at the inner boundary are prescribed in the same manner as for the May event. The CME parameters are again taken from the DONKI catalog and are listed in Table~\ref{tab:cme_parameters}. The ensemble study was conducted as before by varying the density and velocity of CME1. The in-situ measurements from Aditya~L1, covering 2025-11-11 22:30 to 2025-11-12 02:00, are processed using the same analytic procedure as before (see Figure~\ref{fig: Input Nov}). The resulting fit parameters are given in Appendix Table~\ref{tab:fit_params}. Using the same transit-time estimation approach as for the previous event, the \texttt{MagPIE} simulation start time is determined by applying a delay of \(t_{\mathrm{delay}}^{Nov} = \frac{185\,R_E}{v_d^{Nov}}\) following the CME arrival at L1. For the November event, the spread in ensemble-derived peak velocities (see Table \ref{tab:ea_metrics_2}) corresponding to a propagation-delay uncertainty is calculated in a similar way to the case of May.

\section{Results}
\label{sec:Results}
We present the SWASTi-derived CME properties at various vantage points, including L1 and the corresponding downstream modeling results of the MI system from \texttt{MagPIE} for both storms in the following sections.

\subsection{The May superstorm}

\begin{figure*}
    \centering
    \includegraphics[width=1\linewidth]{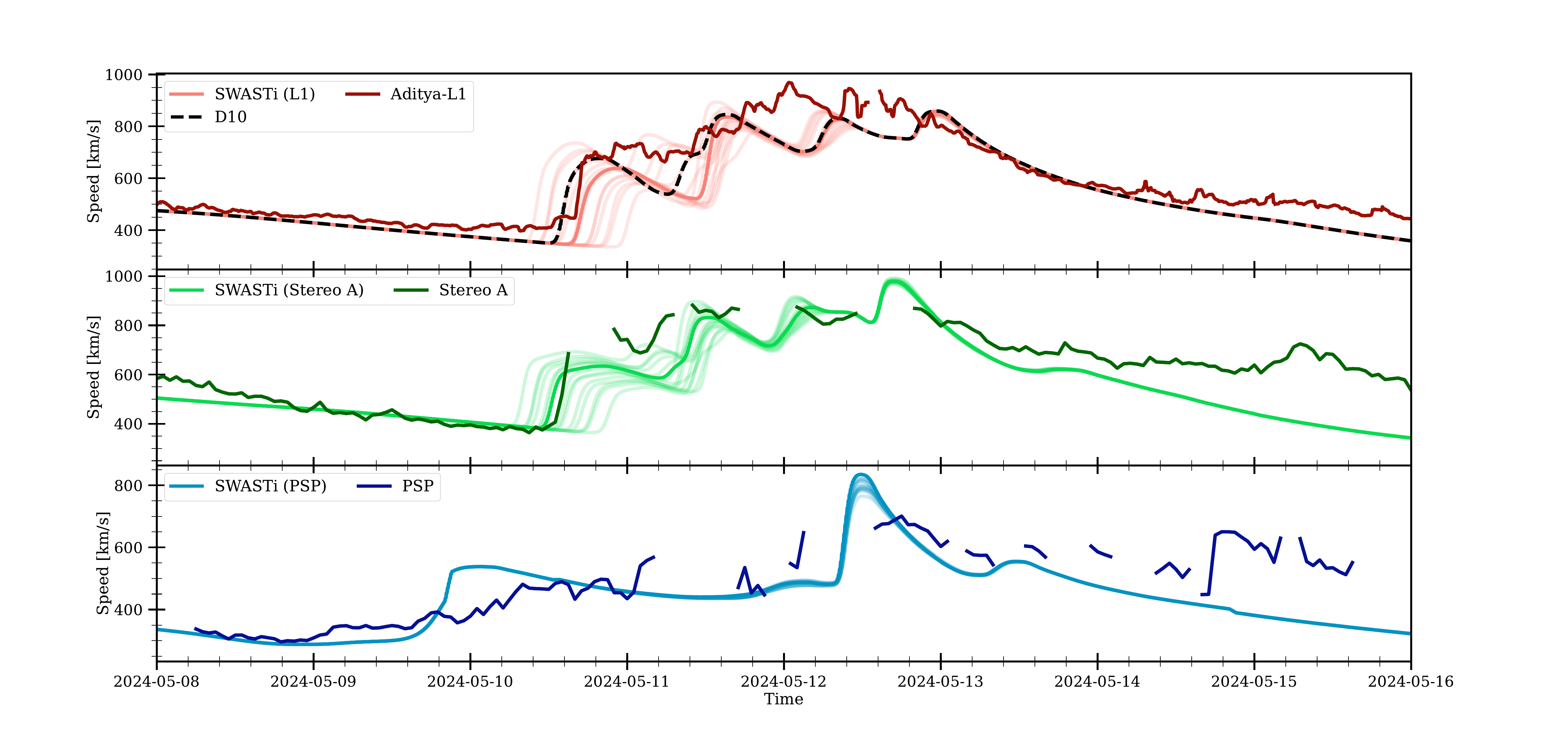}
    \caption{Comparison of solar wind speed from observations (dark curves) and SWASTi simulations (light curves) at Aditya~L1 (top), STEREO-A (middle), and PSP (bottom) for the May superstorm using the SWASTi FRi3D model. The ensemble members illustrate the sensitivity of the modeled profiles to variations in CME speed and density. The most opaque model curve denotes the baseline simulation using the CME parameters in Table~\ref{tab:cme_parameters}. The black dashed line in the first panel represents the ensemble run with the minimum $\mathcal{S}$ (see Appendix).}
    \label{fig: SWASTi May}
\end{figure*}

The plasma velocity predicted by the SWASTi model are compared with in-situ measurements from Aditya~L1, STEREO-A, and PSP during 2024 May 8-16 (see Figure~\ref{fig: SWASTi May}). The darker curves in each panel correspond to the in-situ measurements from the respective spacecraft, while the lighter curves show the SWASTi model outputs. The ensemble simulations, generated by perturbing the CME parameters, are included to allow a direct comparison with the observations. Among the lighter curves, the most opaque represents the baseline simulation that uses the CME parameters listed in Table~\ref{tab:cme_parameters}. Across all three vantage points, the model successfully reproduces the overall temporal evolution and the timing of major enhancements associated with transient structures. The CME arrival time is determined from the SWASTi simulation based on both the peak solar wind speed and the arrival of the associated shock. This is compared with the arrival time reported in the CME Scoreboard\footnote{\url{https://kauai.ccmc.gsfc.nasa.gov/CMEscoreboard/}}
% \citep{riley2018scoreboard}
to quantify the timing offset, where a positive delay indicates that SWASTi predicts a later arrival and a negative delay indicates an earlier arrival. The delays corresponding to all ensembles are reported in Tables~\ref{tab:ea_metrics} and \ref{tab:ea_metrics_2}. A key result evident from all three panels of Figure~\ref{fig: SWASTi May} is the excellent accuracy with which SWASTi reproduces the arrival times of the CMEs at different vantage points. This multivantage agreement in arrival timing across widely separated spacecraft highlights the robustness of SWASTi’s solar wind forecasting performance. To determine the start time of the \texttt{MagPIE} simulation, we select the ensemble run that has the minimum \(\mathcal{S}\) score, a composite metric combining the correlation, normalized RMSE, and normalized standard deviation with equal weighting (see Appendix~\ref{app:Sigma}) for all the vantage points. For the May event, run D10 from Table \ref{tab:ea_metrics} is chosen, yielding a constant translation velocity of \(v_d^{May} = 676\,\mathrm{kms^{-1}}\). Using the corresponding transit-time estimate, the simulation start time is set to 2025-05-10 15:28 UT. If only the SWASTi outputs were available, the spread in CME velocities across the ensemble members, ranging from \(555\) to \(735\,\mathrm{km\,s^{-1}}\), would translate into an uncertainty of approximately 10 minutes in the estimated propagation delay from L1 to the \texttt{MagPIE} boundary. This uncertainty is consistent with the estimated timing uncertainty for a disturbance to travel from L1 to the ionosphere via the subsolar magnetopause, using empirical relations \citep{chakrabarty2005evidence}.

\begin{figure}
    \centering
\includegraphics[width=1\linewidth]{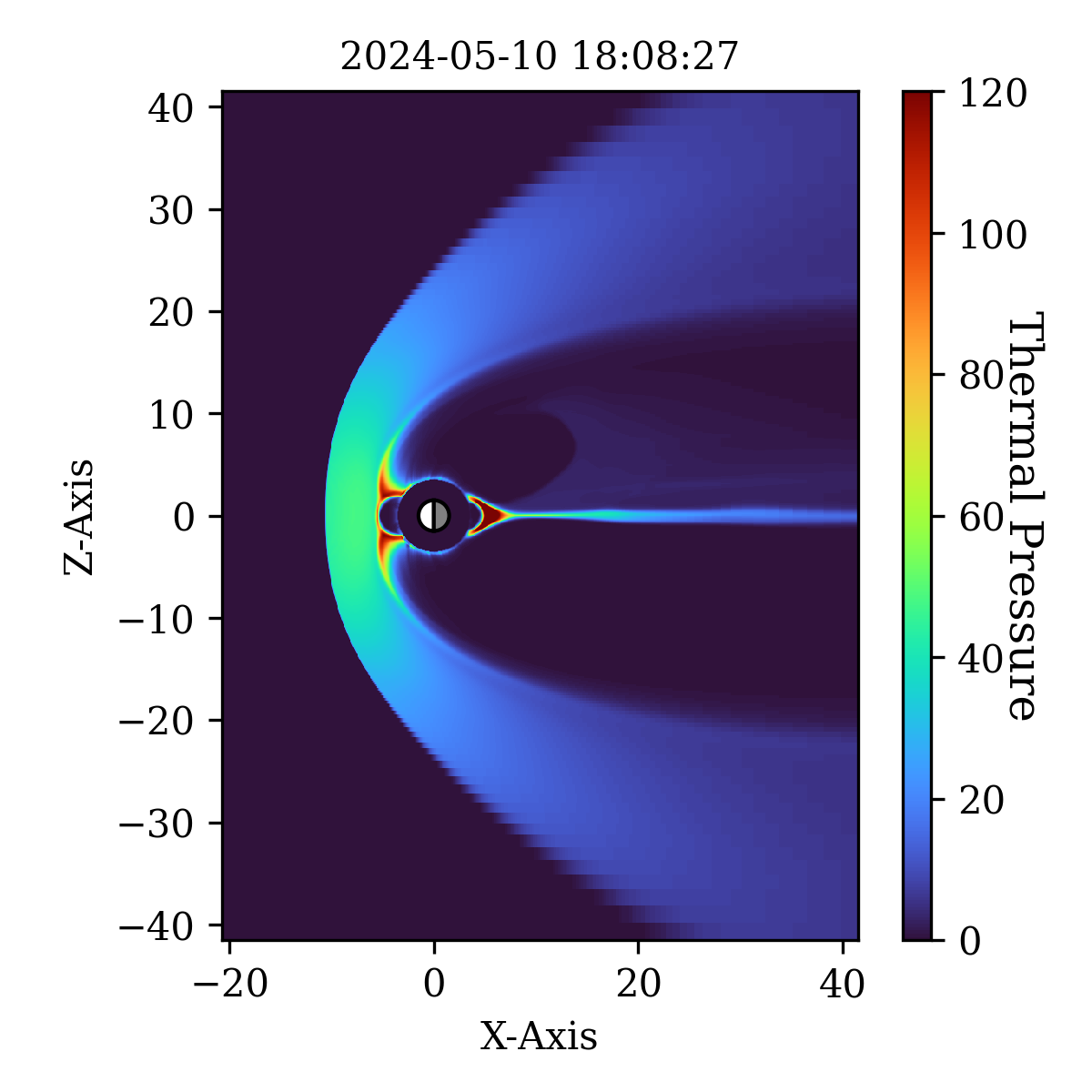}
    \caption{The thermal pressure profile of the magnetosphere under extreme compression during the May superstorm with the magnetopause standoff at 5.52$R_E$.}
    \label{fig: Pressure May}
\end{figure}

\begin{figure}
    \centering
\includegraphics[width=1\linewidth]{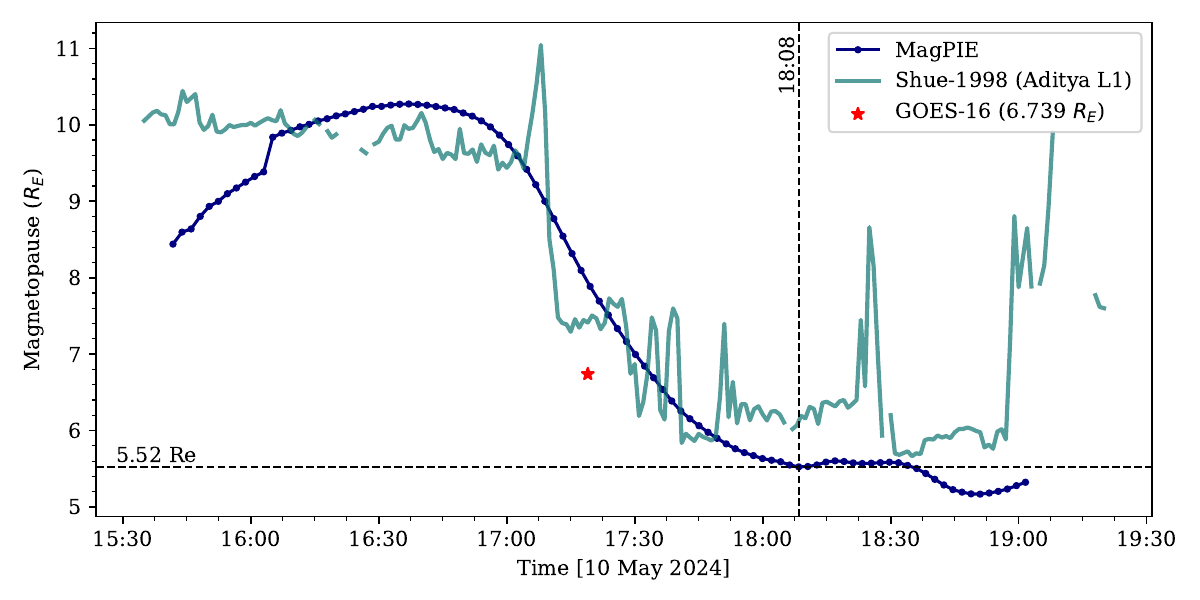}
    \caption{Subsolar magnetopause location on 10 May 2024 as predicted by \texttt{MagPIE} (blue) and by the Shue et al.\ (1998) model using Aditya~L1 solar wind conditions (green). The horizontal dashed line marks the saturated \texttt{MagPIE} standoff distance of 5.52~$R_E$ due to the shock impact at 18:08 UT (vertical dashed line). The red point corresponds to the magnetopause crossing of the GOES 16 satellite.}
    
    \label{fig: Magpause May}
\end{figure}

Figure \ref{fig: Pressure May} illustrates the extreme compression of the magnetopause during the storm at 18:08:27 UT on the 10th of May, 2024, with the dayside magnetospheric cavity contracting into a highly compact structure. The magnetospheric cusps shift to lower latitudes, accompanied by a pronounced enhancement in thermal pressure. The subsolar magnetopause standoff distance obtained from the \texttt{MagPIE} simulation, along with the empirical prediction from the Shue et al.\ (1998) model, calculated using upstream solar wind parameters derived from Aditya~L1, is shown in Figure~\ref{fig: Magpause May}. A data point marking the magnetopause crossing of the GOES 16 satellite at its compressed state is also shown in the figure. The \texttt{MagPIE} results (blue curve) show a gradual compression of the magnetopause beginning shortly after 17:00~UT, followed by a rapid decrease from $\sim 10\,R_E$ to below $6\,R_E$ as the dynamic pressure sharply increases during the CME-driven disturbance \citep{Hayakawa2024,2025FlashdataGannon,2024Gannon}. 
% \stn{cite, others also have seen it.}
The Shue et al estimation (green curve) also shows a strong compression during this period, capturing the overall trend but exhibiting more short-timescale variability due to sensitivity to fluctuations in the Aditya~L1 measurements. Both curves converge to $\sim 5.5\,R_E$, during the magnetospheric compression. This compressed magnetopause standoff distance is consistent with results from the MAGE simulations and NASA visualizations. This agreement demonstrates that the simulation captures the large-scale magnetopause dynamics while also providing improved temporal coherence compared to empirical estimates.

\begin{figure*}
    \centering
    \includegraphics[width=1\linewidth]{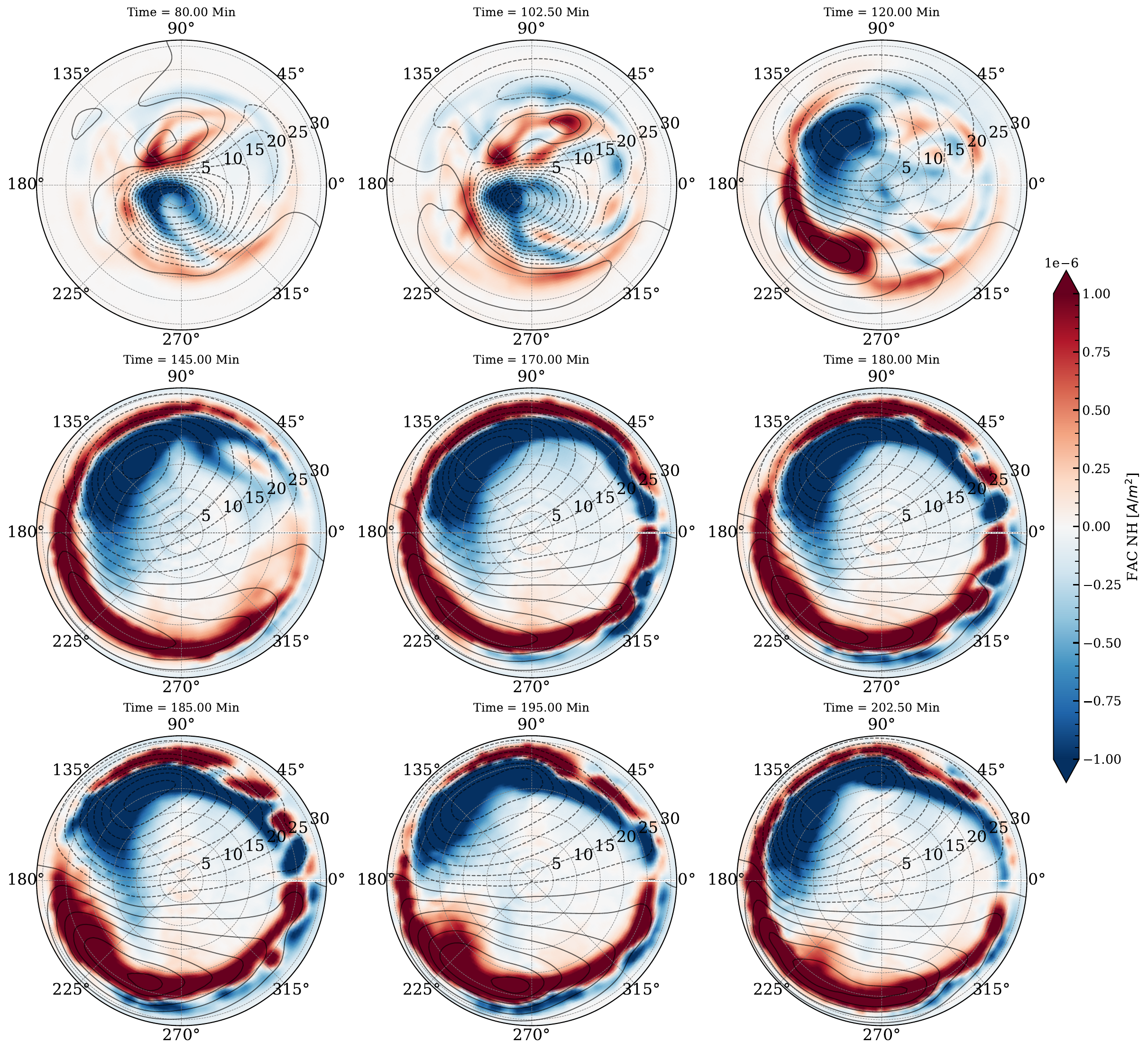}
    \caption{Figure shows FAC patterns and ionospheric equipotential contours (representing ionospheric convection) at key times in the simulation during the initial few hours of the CME shock in the May storm. Solid lines indicate negative potential contours, while dashed lines denote positive contours.}
    \label{fig: FAC May}
\end{figure*}

Figure \ref{fig: FAC May} presents the time series of the FAC distribution together with ionospheric potential contours. At $t = 80$ min, the FAC pattern reflects typical northward IMF conditions, with a strong NBz current associated with antisunward flow across the polar cap. The increase in solar wind dynamic pressure is reflected in the ionospheric FACs through a two-phase response: an initial, weak R2-sense transient current originating on the dayside, followed by a stronger and more prominent R1-sense current \citep{keller2002, Sirsha2026}.
Although the initial response is not clearly evident in the FAC profiles, by \(t = 102.5\) min, new dayside potential contours and R1-sense currents emerge, marking the dominant second phase of the response to the solar wind dynamic pressure enhancement driven by the increases in solar wind density and velocity around 17:30 UT (see Figure \ref{fig: Input May}). At $t = 120$ min, the northward IMF $B_z$ FAC signatures completely vanish, and R1-sense currents begin to intensify at lower latitudes, reflecting the southward turning of the IMF (see the markings in bottom two panels of Figure \ref{fig: Input May}). As IMF $B_z$ becomes increasingly southward, the polar cap expands, reaching a co-latitude of approximately $30^\circ$ by $t = 145$ min, with strong R1-sense currents dominating.

By $t = 170$ min, nightside FACs begin to fragment, forming bead-like structures that propagate sunward along the midnight-evening and midnight-pre-morning sectors. Between $t = 145$ and $t = 202.5$ min, the two-cell polar cap convection pattern shifts: the negative cell moves anticlockwise and contracts until $t = 185$ min, after which it shifts clockwise again. This behavior is consistent with the observed transition of the IMF $B_y$ component from negative to positive (see the markings in bottom two panels of Figure \ref{fig: Input May}).

\subsection{The November storm}
\begin{figure*}
    \centering
    \includegraphics[width=1\linewidth]{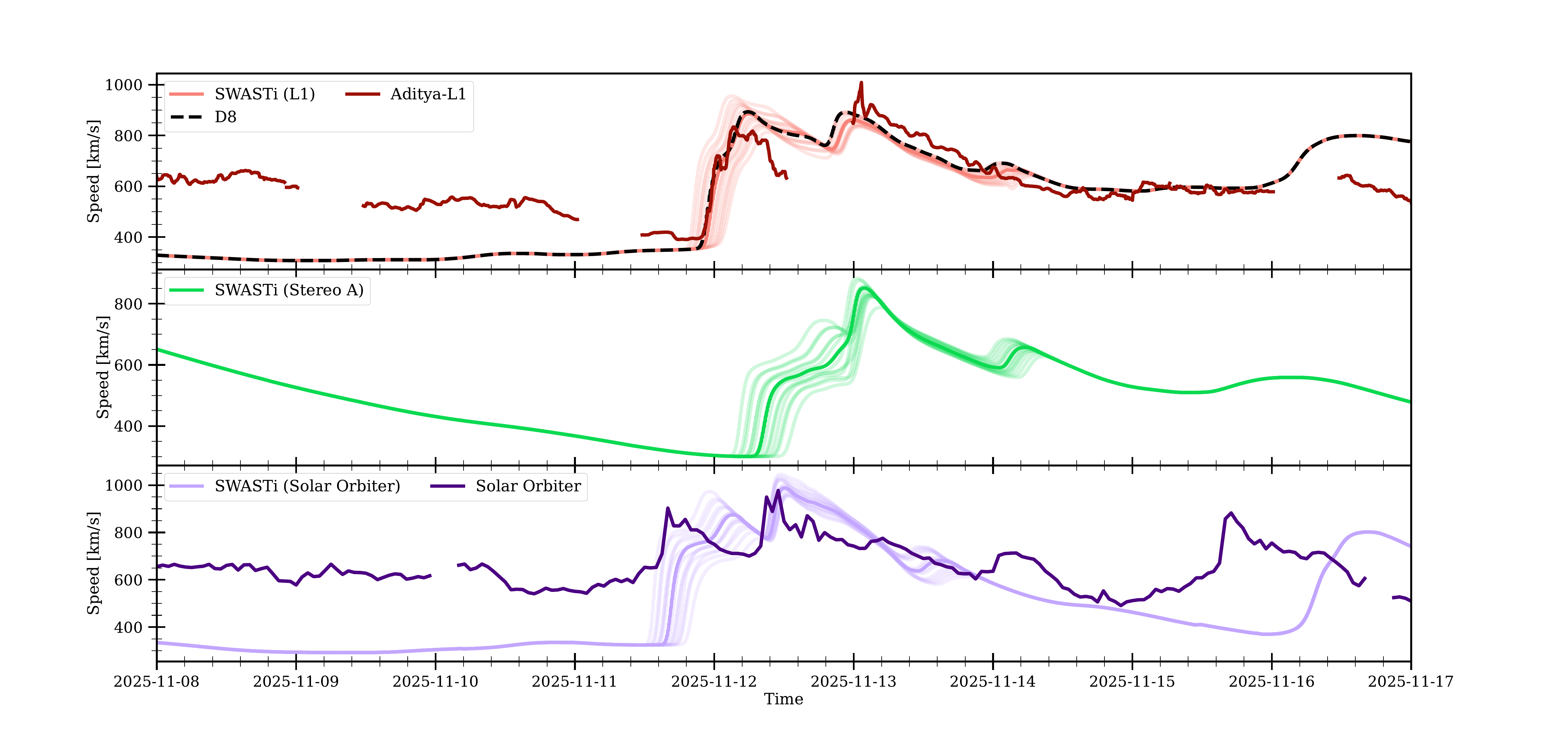}
    \caption{Solar wind speed profiles from Aditya~L1 (top), STEREO-A (middle), and Solar Orbiter (bottom), compared with the corresponding SWASTi FRi3D simulations. The lighter curves represent the ensemble of model runs generated by varying the CME input parameters, while the observed spacecraft measurements are shown in darker shades. The ensemble highlights how the propagation profile responds to changes in CME speed and density, with the most opaque model curve denoting the baseline parameter set (see Table~\ref{tab:cme_parameters}). The black dashed line in the first panel represents the ensemble run with the minimum $\mathcal{S}$ (see Appendix).}
    \label{fig: SWASTi Nov}
\end{figure*}

Similar to the May superstorm, we present the SWASTi reconstruction of the solar wind conditions during the 2025 November event, together with in-situ measurements from Aditya~L1 and Solar Orbiter in Figure~\ref{fig: SWASTi Nov}. For Aditya~L1 and Solar Orbiter, the darker curve denotes the spacecraft measurements, while the lighter curves depict the corresponding SWASTi simulation profile, including the ensemble generated from perturbations to the CME parameters. STEREO-A data is not available during this period.
% As in the previous case, the ensemble spread provides a measure of sensitivity to input uncertainties, with the most opaque curve representing the baseline run derived from the CME parameters listed in Table~\ref{tab:cme_parameters}.
As with the May superstorm, the CME arrival time is compared against the CME Scoreboard to quantify any temporal offsets. The resulting delays are included in Table~\ref{tab:cme_parameters}. Similarly, for the November event, run D8 from Table \ref{tab:ea_metrics_2}, which has the minimum \(\mathcal{S}\) at all vantage points, is selected. The corresponding translation velocity is \( v_d^{Nov}=893\,\mathrm{km\,s^{-1}}\), resulting in a \texttt{MagPIE} simulation start time of 2025-11-11 22:52 UT. If only the SWASTi outputs were available, the ensemble-derived CME velocities range from \(812\) to \(955\,\mathrm{km\,s^{-1}}\). The difference between the propagation delays calculated using these lowest and highest velocities is approximately 3 minutes, representing the timing uncertainty associated with the ensemble velocity spread.

\begin{figure}
    \centering
\includegraphics[width=1\linewidth]{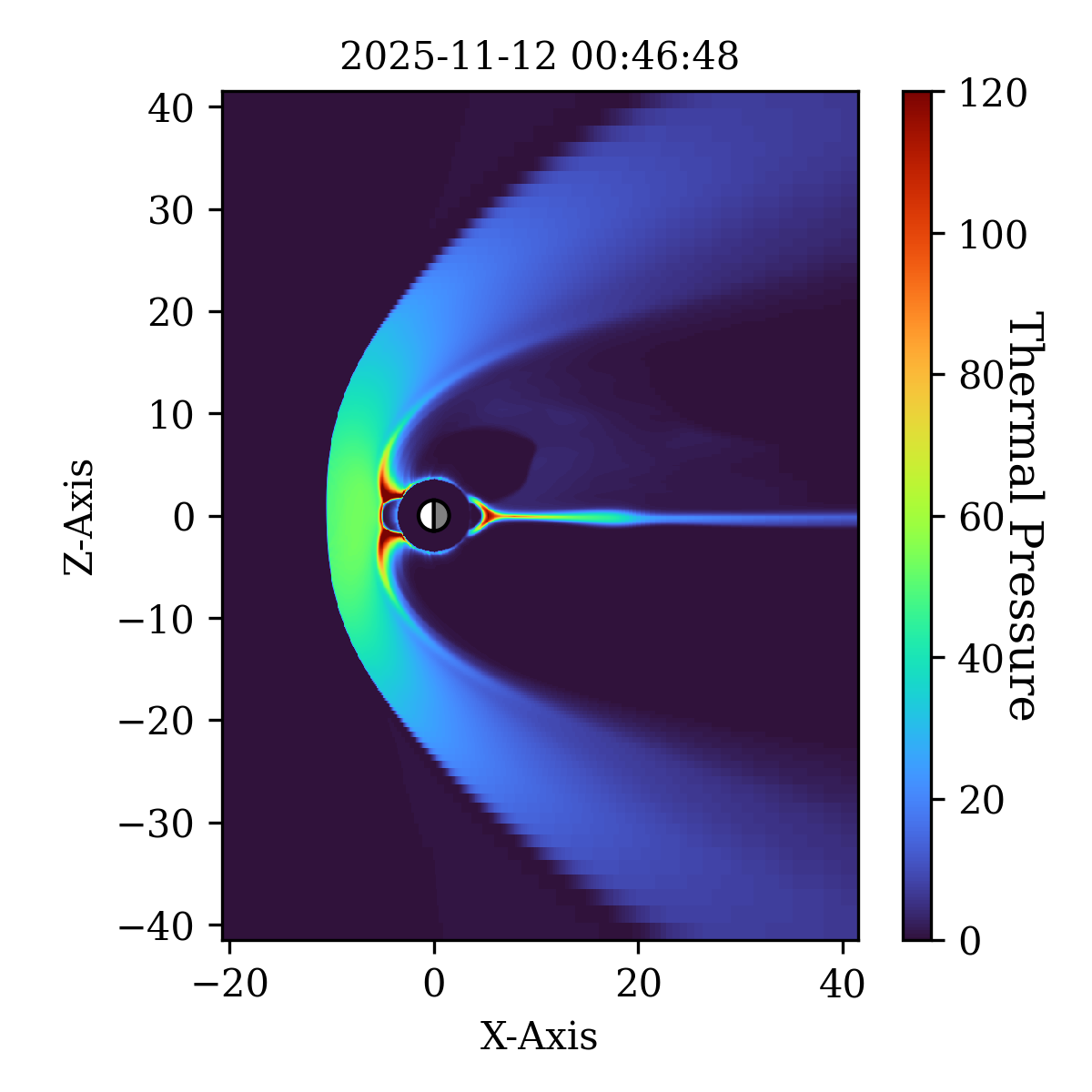}
    \caption{The thermal pressure profile of the magnetosphere under extreme compression during the November storm with the magnetopause standoff at around 5$R_E$.
    }
    \label{fig: Pressure Nov}
\end{figure}

Figure \ref{fig: Pressure Nov} shows the magnetospheric thermal pressure during the event. The dayside magnetosphere undergoes strong compression in response to the sudden increase in solar wind dynamic pressure associated with the CME shock. Persistent southward IMF \(B_z\) further drives enhanced nightside activity. The snapshot \ref{fig: Pressure Nov} shows a large-scale plasmoid in the magnetotail. Multiple reconnection-generated plasmoids form and propagate earthward over time.

\begin{figure}
    \centering
    \includegraphics[width=1\linewidth]{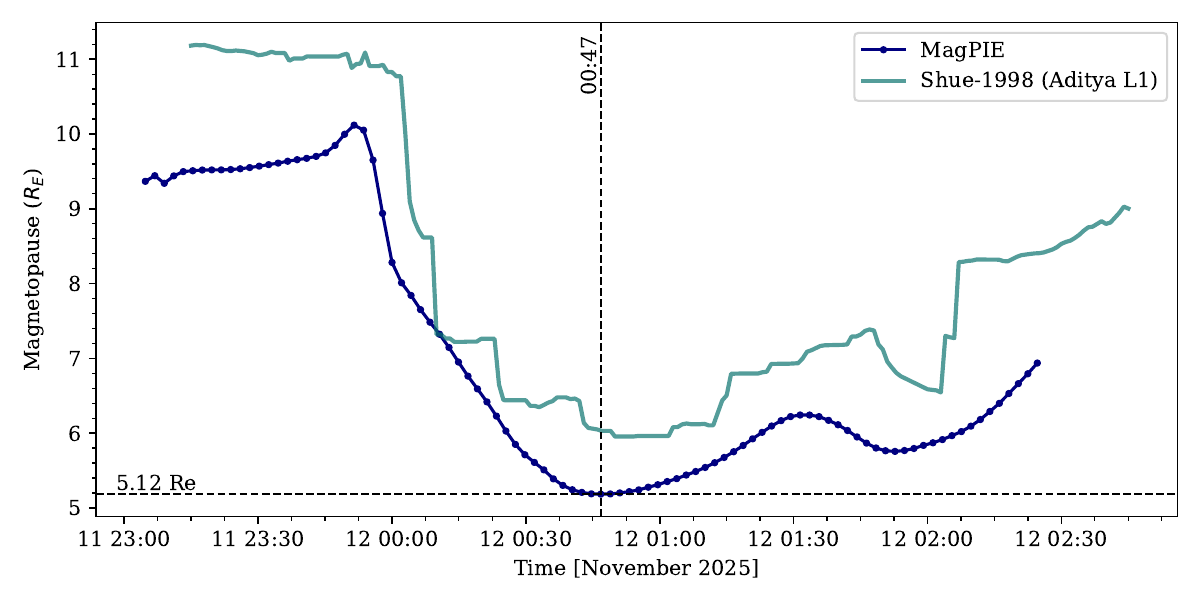}
    \caption{The modeled subsolar magnetopause positions for 11--12 November 2025 are shown, with \texttt{MagPIE} results in blue and the Shue et al.\ (1998) model driven by Aditya~L1 solar-wind data in green. The horizontal dashed line represents the minimum standoff distance predicted by \texttt{MagPIE} (5.12~$R_E$), and the vertical dashed line marks the time of maximum magnetospheric compression (12 November, 00:47~UT). We have used a moving average with a window of 15 minutes to fill the data gaps in the Aditya~L1 measurements.
    }
    \label{fig: Magpause Nov}
\end{figure}

The subsolar magnetopause standoff distance derived from the \texttt{MagPIE} simulation alongside the empirical estimates from the Shue et al.\ (1998) model, which are computed using solar wind inputs from Aditya~L1, are shown in Figure~\ref{fig: Magpause Nov}.
% The intermittent gaps in the Shue-model curve arise directly from missing measurements in the SWIS instrument during the CME impact. 
The \texttt{MagPIE} output (blue curve) indicates a pronounced and fast compression of the dayside magnetosphere, with the standoff distance dropping from about $10\,R_E$ to nearly $5\,R_E$ in response to the sudden enhancement in dynamic pressure. Unlike the May event, where successive CMEs maintained the magnetopause at unusually low altitudes for an extended duration, the November event is characterized by a relatively quick recovery of the magnetopause following the passage of the CME.

\begin{figure*}
    \centering
    \includegraphics[width=1\linewidth]{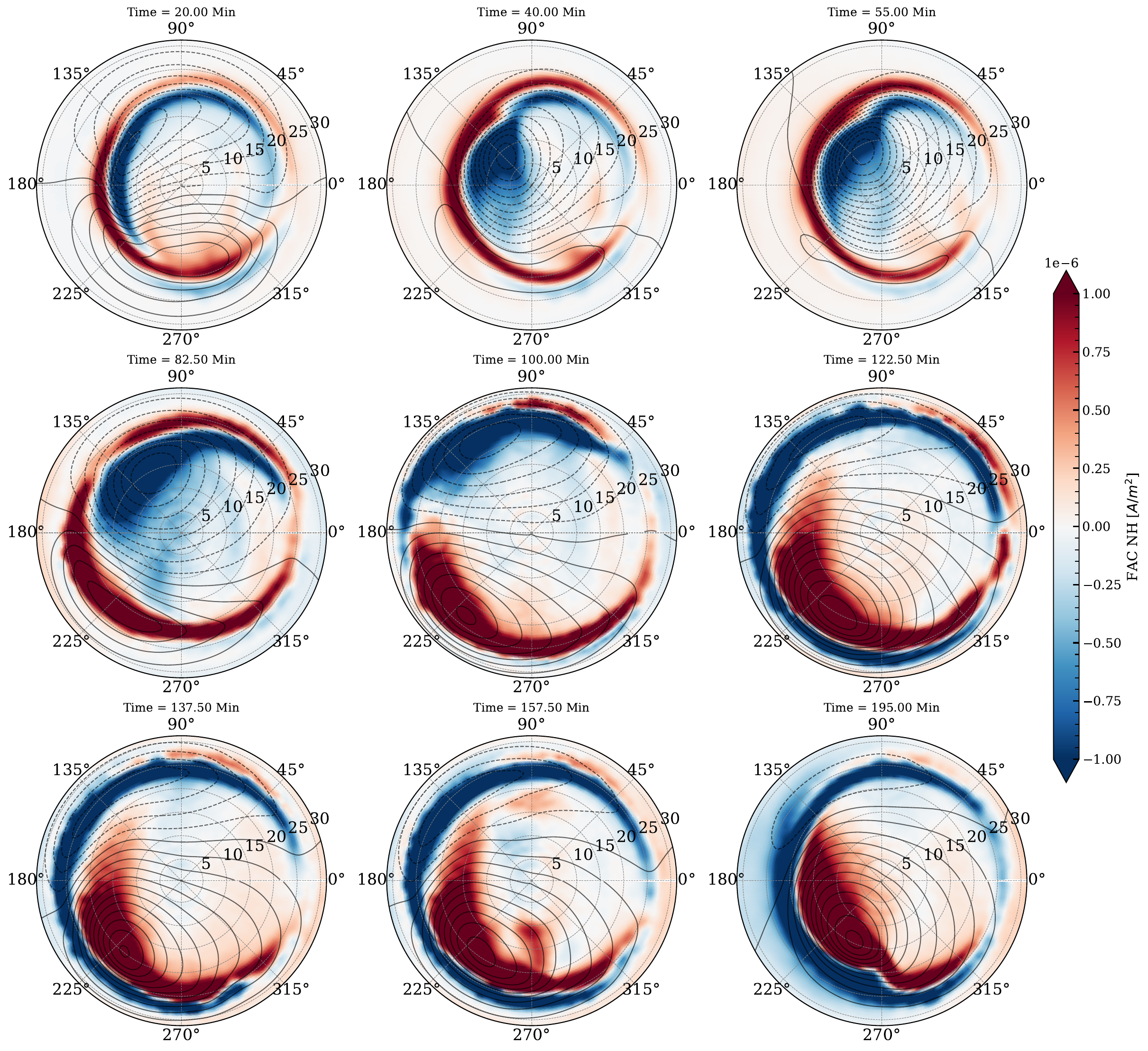}
    \caption{Figure shows FAC patterns and ionospheric equipotential contours (representing ionospheric convection) at key times in the simulation during the initial few hours of the CME shock in the November storm. Solid lines indicate negative potential contours, while dashed lines denote positive contours.}
    \label{fig: FAC Nov}
\end{figure*}

Figure \ref{fig: FAC Nov} presents the \texttt{MagPIE}-derived northern hemispheric FAC evolution during the first CME shock. The sharp increase in solar wind dynamic pressure, driven by rising density and velocity, produces a pronounced R1-sense current intensification around $t \approx 40$ min. This response occurs alongside a shift of the IMF $B_y$ toward a more negative (westward) orientation , causing the ionospheric dual-cell pattern to become asymmetric - the negative cell expands and dominates the polar cap, while the positive FAC sheet wraps around it. As the IMF $B_z$ becomes increasingly southward , the FACs strengthen further, reaching another peak around $t \approx 82.5$ min.

When $B_y$ rotates from westward to eastward, the positive cell begins to spread across the enlarged polar cap. By $t \approx 100$ min (see the markings in the bottom two panels of Figure \ref{fig: Input Nov}), the current sheets have shifted to lower latitudes. Continued rotation of $B_y$ reverses the asymmetry - the negative current sheet now encloses the positive cell by $t \approx 122.5$ min. A fragmentation of the positive FAC sheet appears in the dawn sector near $t \approx 157.5$ min. Toward the end of the interval, as IMF $B_z$ turns northward (around $t \approx 190$ min (see the markings in the bottom two panels of Figure \ref{fig: Input Nov})), the asymmetric dual-cell structure contracts in latitudinal extent.

\section{Discussion}
\label{sec:Discussion}
We discuss several key aspects regarding the modeling results of the two storms in this section.
\subsection{Effect of CME mass density}
The CME propagation speed and arrival time are highly sensitive to the mass density at injection.
% In the current modeling framework, the CME density is either prescribed as a default value ($20 \times 10^{-19}\,\mathrm{kg\,m^{-3}}$) or determined through a trial-and-error approach. 
As an illustration, CME2 for the November event having density $20 \times 10^{-19}\,\mathrm{kg\,m^{-3}}$ results in an arrival-time delay of $-3.03$ hr and a peak velocity of $1164\,\mathrm{km\,s^{-1}}$, in contrast to a delay of $4.88$ hr and a peak speed of $861\,\mathrm{km\,s^{-1}}$ obtained with the lower density case($5 \times 10^{-19}\,\mathrm{kg\,m^{-3}}$). A similar sensitivity to density was also reported in our earlier study using a cone-model CME \citep{Mayank2025}.

This strong sensitivity arises from the role of CME mass density in determining the balance between the CME inertia and the drag exerted by the ambient solar wind \citep{Cargill2004}. For a given injected speed and magnetic structure, a higher density CME carries greater inertia and therefore experiences less deceleration due to solar wind drag, allowing it to maintain higher speeds over a larger distance \citep{Vrsnak2013}. Conversely, a lower-density CME is more strongly coupled to the background solar wind, resulting in enhanced deceleration and delayed arrival at 1 AU. Since the drag force depends on the relative velocity between the CME and the ambient flow, small changes in density can lead to differences in the kinematic evolution of the CME, producing substantial variations in both peak speed and arrival time. Hence, the accurate estimation of CME mass density is critical for improving the predictive capability and operational reliability of the model. 

\subsection{Comparing the storms}

The May interval was a long disturbance produced by a sequence of nearly five CMEs, and this cumulative driving led to broader profiles. In contrast, the November interval corresponds to a much cleaner driving condition with only two CMEs, resulting in a sharper rise in the modelled profiles. For both cases, the shock arrival is accurately captured by the SWASTi model consistent with the available observations (see Figure~\ref{fig: SWASTi May} and \ref{fig: SWASTi Nov}). The May event shows a larger ensemble spread compared to the November event, suggesting that the input parameters are more sensitive in May. 

In both events, the \texttt{MagPIE} simulation is able to capture the overall erosion and recovery of the magnetopause (Figure~\ref{fig: Magpause May} and \ref{fig: Magpause Nov}). The Shue et al.\ empirical estimate is derived from one-minute-cadence Aditya~L1 measurements, which lead to the short-timescale fluctuations. The November event shows a relatively compact and sharp compression, with the magnetopause reaching a minimum of approximately $5.1\, R_E$ near 00:47~UT, whereas the May event displays a more extended interval of compression, reaching about $5.5\,R_E$ around 18:08~UT.

\begin{figure*}
    \centering
    \includegraphics[width=1\linewidth]{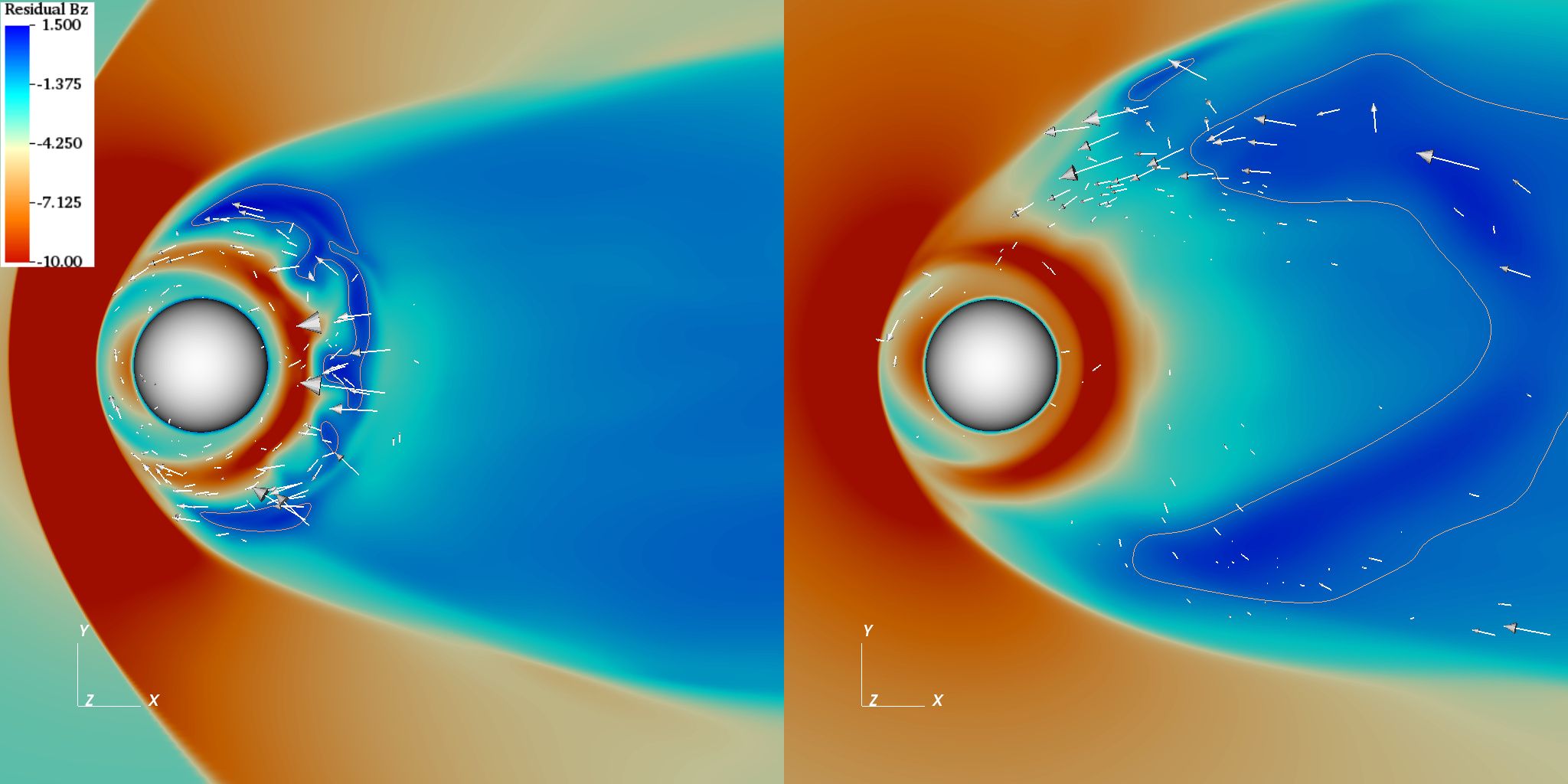}
    \caption{The Figure shows the residual \(B_z\) (in nT) during the May and November CME impacts. In the left panel, dipolarization fronts (DFs) are clearly visible in the near-tail region, along with bursty bulk flows (BBFs) indicated by white arrows showing sunward plasma motion. The right panel presents a snapshot from the November event, where both near-tail flows and DFs are absent. However, the enhanced plasma flow  is present in the flank region.}
    \label{fig: DF May-Nov}
\end{figure*}

Another important difference between the two storms is evident in the nightside FAC profiles.
% : the May event shows fragmented FACs associated with nightside Bursty Bulk Flows (BBFs), whereas these features are absent in the November event. 
The magnetotail during the May superstorm exhibits intense activity, with nightside reconnection and associated dipolarization fronts (DFs) generating transient, localized “bead-like” current enhancements. Figure \ref{fig: DF May-Nov} shows the residual magnetic field \(B_z\) in the equatorial plane (\(xy\) plane at \(z = 0\)) of the global magnetosphere, where mesoscale magnetic islands are clearly visible in the near-tail region for the May superstorm on the left panel. The plasma outflow, known as the Bursty Bulk Flow (BBF)\citep{fu2025dipolarization} from the tailside reconnection region, is indicated by white arrows representing the velocity vector field. The transient mesoscale plasma structures and irregularities associated with dipolarization fronts (DFs), which represent the leading edges of bursty bulk flows (BBFs) \citep{fu2025dipolarization}, are mapped along magnetic field lines and generate transient FAC features in the ionosphere \citep{koikkalainen2025mapping}. These signatures are clearly visible in the nightside FAC profiles in Figure \ref{fig: FAC May} at t = 170, 180, and 185 minutes. In contrast, the right panel of Figure \ref{fig: DF May-Nov} shows predominantly large-scale plasma flow originating from the tail region, with mesoscale DFs not clearly evident during the November storm. Consistently, the FAC time series in Figure \ref{fig: FAC Nov} does not exhibit localized “bead-like” enhancements.

\begin{figure}
    \centering
    \includegraphics[width=1\linewidth]{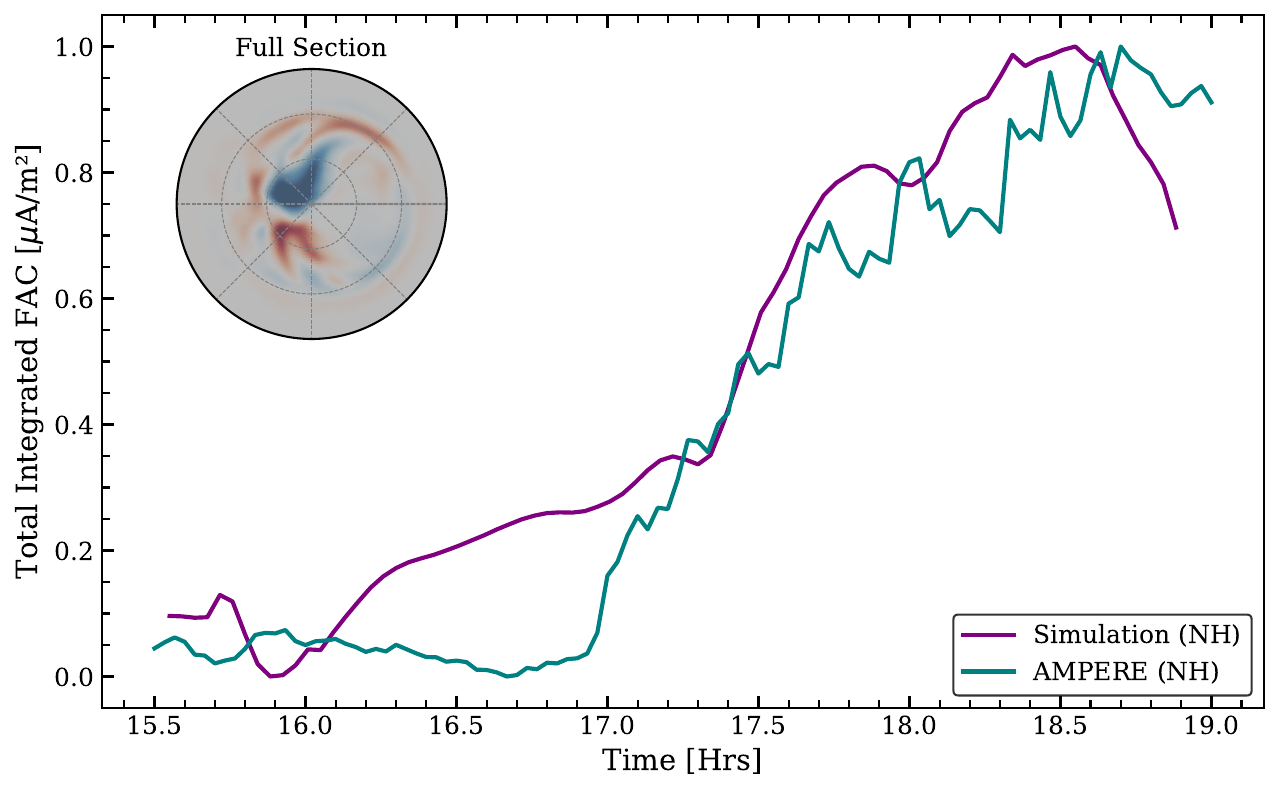}
    \caption{The figure shows the normalized FAC profile and its enhancements during the May superstorm from both simulations and AMPERE observations, with strong agreement in the timing of the intensification at $\sim 17.3 \, \mathrm{UT}$.}
    \label{fig: FAC time}
\end{figure}

Figure \ref{fig: FAC time} compares the timing of northern hemispheric FAC enhancements from the \texttt{MagPIE} simulation with AMPERE observations, showing good agreement, with both indicating an onset near 17.3 UT. A similar comparison is not presented for the November event, as AMPERE data for that interval are not yet available.

% \begin{table*}[ht]
% \centering
% \caption{Comparison of key simulation features between the May superstorm and the November storm.}
% \begin{tabular}{lcc}
% \hline
% \textbf{Feature} & \textbf{May superstorm} & \textbf{November storm} \\
% \hline
% SWASTi SW & & \\
% \hline
% CME arrival & & \\
% \hline
% Magnetopause standoff distance & 5.52~$R_E$ at 10 May 2024 18:08~UT. & 5.18~$R_E$ at 12 November 2025, 00:47~UT \\
% \hline
% \end{tabular}
% \end{table*}

\subsection{Capabilities \& Caveats}
The SWASTi model demonstrates strong capability in capturing solar wind properties across multiple vantage points and accurately reproducing CME arrival times. It also offers enhanced flexibility through its PLUTO-based modular architecture, allowing users to balance computational efficiency and physical fidelity according to operational or scientific needs. A key strength of SWASTi is its ability to trace CMEs, enabling detailed three-dimensional characterization of their structure, including deformation and interaction with the ambient solar wind \citep{Mayank2023}. The model completes a single CR run in approximately four hours on 8 cores of an 11th Gen Intel Core i9 CPU, making it well-suited for operational applications.

The \texttt{MagPIE} framework effectively captures global magnetospheric dynamics, including a strong agreement in the compressed magnetopause standoff distance. It also reproduces mesoscale features such as BBFs under appropriate solar wind forcing, as observed during the May storm. The MI-coupling module reproduces key FAC morphologies, including bead-like localized enhancements, and the timing of FAC intensifications agrees well with observations, supporting the physical consistency of the model.

However, several parameters required for operational forecasting remain poorly constrained within the SWASTi model. Key CME properties such as magnetic flux content, flux-rope tilt, and plasma density are assigned empirically due to the lack of event-specific observations. Since the model relies on CME inputs from the DONKI catalogue, any uncertainties in the catalogue parameters are inevitably carried into the simulation through the CME-injection process. The uncertainties in the GONG and ADAPT synoptic maps introduce background solar-wind uncertainties that are directly reflected in the solution. When SWASTi outputs are subsequently used as inputs to the \texttt{MagPIE} module, these uncertainties accumulate further. The fitting performed using Aditya L1 in-situ measurements provides the boundary conditions for \texttt{MagPIE}, and thus any inaccuracies or data gaps, particularly for events with sparse data such as the November storm, degrade the quality of the fit and propagate into the downstream modeling.

\texttt{MagPIE} simulations are designed for scientific analysis rather than optimized for operational use. They are computationally demanding, requiring an approximate computational cost of around 40,000 CPU hours. In our study, the absence of an inner magnetospheric module in \texttt{MagPIE} leads to an underestimation of the R2 current system. However, the primary current intensification occurs in the R1 system, which is the main focus in this work. Additionally, the use of static ionospheric conductance values may affect the quantitative FAC intensities, although the qualitative features remain unchanged. These caveats will be addressed in future versions of the combined framework. 

\section{Conclusions}
\label{sec:Conclusion}
This work demonstrates the capability of the combined SWASTi-\texttt{MagPIE} framework through the modeling of the May superstorm and the November storm. The conclusions of this study are as follows.

\begin{itemize}
\item The study demonstrated the capability of the SWASTi-\texttt{MagPIE} framework for end-to-end modeling and analysis of heliospheric and geospace plasma by using observational inputs ranging from photospheric magnetograms to in situ measurements from Aditya L1.

\item The ensemble study enabled exploration of a range of CME parameters and their influence on heliospheric plasma evolution. These parameters were further constrained and the ensemble member selected for downstream modeling is chosen based on the minimum $\mathcal{S}$ score, using comparisons with observations from multiple spacecraft at different vantage points. This approach enhances the reliability of the results and provides tighter constraints on the simulated CME evolution.

\item The SWASTi–\texttt{MagPIE} interface is established by identifying the SWASTi ensemble member that best matches the observations, extracting its CME speed at L1, and using this value to determine the travel time to the upstream \texttt{MagPIE} boundary. The Aditya-L1 solar-wind and IMF measurements are subsequently shifted in time according to this delay and imposed as the \texttt{MagPIE} boundary conditions. The range of delays across the SWASTi ensemble quantifies the associated timing uncertainty and provides a foundation for future forecasting applications.

\item The integration of the \texttt{MagPIE} framework with time varying L1 data enables detailed investigations of the impacts of a broad range of solar eruptive events on the global and mesoscale plasma processes in the geospace. Utilizing this capability, the present study compares multiple geoeffective storms with particular emphasis on mesoscale magnetospheric phenomena, such as BBFs, and their influence on ionospheric FACs. Comparison with AMPERE observations also shows strong agreement in the timing of the FAC intensification.

\item The FAC response to the magnetospheric disturbance differs markedly between the two events studied here. This difference arises from the absence of tailside BBFs and associated DFs during the November storm. Although both the May and November events are driven by solar wind forcing under southward IMF conditions, their pre-existing magnetospheric configurations and magnetotail dynamics differ significantly, leading to distinct mesoscale responses. \texttt{MagPIE} successfully captures these differences and their effects on the morphological evolution of the current systems.

\end{itemize}

\begin{acknowledgments}
All computations presented in this work have been carried out using the facilities provided at IIT Indore, the Max Planck Institute for Astronomy Cluster: VERA, which is a part of the Max Planck Computing and Data Facility (MPCDF). S.N. and J.J.A. would like to express gratitude for the financial support received through the Prime Minister’s Research Fellowship. The work of AS, DC, and AK is supported by the Department of Space, Government of India. BV would like to thank the support of ANRF Adavanced Research Grant No. ANRF/ARG/2025/009258/EAS. We acknowledge the use of publicly available data from the ASPEX and MAG payloads aboard the Aditya~L1 mission of the Indian Space Research Organisation (ISRO), archived at the Indian Space Science Data Centre (ISSDC). We acknowledge the NASA Community Coordinated Modeling Center (CCMC) and the Moon to Mars Space Weather Analysis Office for providing the DONKI catalog used in this study.
\end{acknowledgments}

\appendix

\section{Statistics for Ensemble runs}
\label{app:Sigma}
The SWASTi ensemble runs were used to determine the solar wind velocity profile that best matches the L1 observations. Since the outer MHD boundary of \texttt{MagPIE} is located at -50$R_E$, the solar wind profile must be propagated inward from the L1 vantage point. Tables \ref{tab:ea_metrics} and \ref{tab:ea_metrics_2} summarize the correlation with L1 observations (cc), root mean square error (RMSE), normalized standard deviation (STD), and the score factor $\mathcal{S}$, which is computed by assigning equal weights to the other three metrics \citep{Mayank2022}, for all ensemble runs. The factor $\mathcal{S}$ is calculated as follows:
\begin{equation}
\mathcal{S} = (1 - \mathrm{cc})^2
       + \left( \frac{\mathrm{RMSE}}{100} \right)^2
       + \mathrm{STD}^2
\end{equation}
The tables also include the delay in arrival time of the CME shock, where a positive value indicates that the simulated CME arrived later than the observed event. Based on these metrics, the constant velocities from runs Ea D10 (May storm) and Ea D8 (November storm) were selected for propagating the solar wind profiles from L1 to the \texttt{MagPIE} boundary, as these runs exhibit the minimum $\mathcal{S}$, which generally corresponds to the smallest arrival-time error. The corresponding velocities are 676 km/s and 893 km/s for May and November events, respectively, as mentioned in section \ref{sec:Results}. It is worth noting that the minimum arrival-time error is not always associated with the minimum \(\mathcal{S}\), as the complex structure of a CME can produce multiple velocity peaks, as seen in Figure \ref{fig: SWASTi May}.

% \begin{table*}[h!]
% \centering
% \begin{tabular}{l c c}
% \hline
% \textbf{Correlation between SWASTi and Aditya L1} & \textbf{Nov Event} & \textbf{May Event} \\
% \hline
% $v$               &      0.88679              &   0.92128                 \\
% Density           &      0.53405              &   0.60297                 \\
% $B_x$             &      -0.34623             &  -0.77659                  \\
% $B_y$             &       0.63524             &    -0.87782                \\
% $B_z$             &       0.04512             &    0.74574                \\
% \hline
% \end{tabular}
% \label{tab:event_comparison}
% \end{table*}

\begin{table*}[h!]
\centering
\caption{Performance metrics (correlation, RMSE, STD, $\mathcal{S}$, arrival delay, arrival delay using the first rise and the peak speed}) for the SWASTi-CME ensemble  datasets (D1--D15) for May superstorm at L1 vantage point.
\begin{tabular}{l c c c c c c c}
\hline
\textbf{Dataset} & \textbf{Correlation} & \textbf{RMSE} & \textbf{STD} & \textbf{$\mathcal{S}$} & \textbf{\shortstack{Delay (velocity peak)\\(hours)}} & \textbf{\shortstack{Delay (shock arrival)\\(hours)}} & \textbf{\shortstack{Peak velocity\\(km/s)}} \\
\hline
Ea D1  & 0.88 & 100 & 0.02 & 1.02 & 6.15 & -1.35 & 638.48 \\
Ea D2  & 0.79 & 146 & 0.07 & 2.19 & 11.48 & 5.82 & 555.77 \\
Ea D3  & 0.90 & 102 & 0.09 & 1.06 & 6.65 & -1.18 & 631.65 \\
Ea D4  & 0.84 & 93 & 0.14 & 0.92 & 1.07 & -6.02 & 708.98 \\
Ea D5  & 0.89 & 95 & 0.01 & 0.91 & 4.73 & -1.52 & 637.48 \\
Ea D6  & 0.90 & 91 & 0.13 & 0.85 & 4.98 & -3.18 & 657.35 \\
Ea D7  & 0.81 & 138 & 0.02 & 1.95 & 10.32 & 3.65 & 583.00 \\
Ea D8  & 0.84 & 128 & 0.05 & 1.65 & 9.15 & 3.32 & 581.90 \\
Ea D9  & 0.77 & 105 & 0.26 & 1.24 & -0.35 & -8.43 & 735.50 \\
Ea D10 & 0.88 & 89 & 0.08 & 0.82 & 3.15 & -3.85 & 676.29 \\
Ea D11 & 0.87 & 109 & 0.03 & 1.21 & 7.57 & 0.98 & 607.44 \\
Ea D12 & 0.83 & 130 & 0.02 & 1.71 & 9.15 & 1.65 & 599.85 \\
Ea D13 & 0.84 & 121 & 0.01 & 1.48 & 7.82 & 0.98 & 612.81 \\
Ea D14 & 0.88 & 90 & 0.00 & 0.83 & 2.82 & -3.52 & 666.08 \\
Ea D15 & 0.84 & 94 & 0.20 & 0.94 & 1.82 & -6.02 & 701.06 \\
\hline
\end{tabular}
\label{tab:ea_metrics}
\end{table*}

\begin{table*}[h!]
\centering
\caption{Performance metrics (correlation, RMSE, STD, $\mathcal{S}$, arrival delay, arrival delay using the first rise and peak speed})) for the SWASTi-CME ensemble datasets (D1--D15) for the November storm at L1 vantage point.
\begin{tabular}{l c c c c c c c}
\hline
\textbf{Dataset} & \textbf{Correlation} & \textbf{RMSE} & \textbf{STD} & \textbf{$\mathcal{S}$} & \textbf{\shortstack{Delay (velocity peak)\\(hours)}} & \textbf{\shortstack{Delay (shock arrival)\\(hours)}} & \textbf{\shortstack{Peak velocity\\(km/s)}} \\
\hline
Ea D1  & 0.92 & 64 & 0.05 & 0.41 & 7.82 & -0.35 & 885.06 \\
Ea D2  & 0.89 & 76 & 0.05 & 0.59 & 9.82 & 1.15 & 838.73 \\
Ea D3  & 0.86 & 83 & 0.08 & 0.72 & 5.82 & -1.85 & 926.46 \\
Ea D4  & 0.86 & 86 & 0.03 & 0.76 & 10.32 & 1.82 & 829.79 \\
Ea D5  & 0.90 & 70 & 0.07 & 0.51 & 6.32 & -2.02 & 920.79 \\
Ea D6  & 0.90 & 70 & 0.05 & 0.50 & 6.98 & -0.68 & 898.94 \\
Ea D7  & 0.90 & 72 & 0.04 & 0.53 & 8.98 & 0.82 & 856.77 \\
Ea D8  & 0.93 & 59 & 0.06 & 0.36 & 7.48 & -0.85 & 893.10 \\
Ea D9  & 0.87 & 84 & 0.02 & 0.73 & 9.65 & 1.48 & 842.27 \\
Ea D10 & 0.84 & 89 & 0.08 & 0.83 & 5.32 & -2.52 & 940.12 \\
Ea D11 & 0.92 & 63 & 0.05 & 0.40 & 8.65 & 0.15 & 865.79 \\
Ea D12 & 0.90 & 72 & 0.03 & 0.53 & 8.32 & 0.48 & 870.52 \\
Ea D13 & 0.90 & 70 & 0.06 & 0.51 & 6.48 & -1.52 & 913.04 \\
Ea D14 & 0.85 & 90 & 0.04 & 0.83 & 11.15 & 2.32 & 812.79 \\
Ea D15 & 0.79 & 105 & 0.10 & 1.16 & 4.65 & -3.02 & 955.04 \\
\hline
\end{tabular}
\label{tab:ea_metrics_2}
\end{table*}

\section{Parameters for Spline fit to MagPIE Input}
Table \ref{tab:fit_params} lists the spline fitting parameters obtained from the Aditya L1 observations at L1. The corresponding functional forms are described by Equation \ref{eq:sigmoid_gaussian} in Section \ref{sec:Methodology}. The fitted functions are given input to \texttt{MagPIE}.

\begin{table*}[h]
\centering
\caption{Fitted parameters for the solar wind and IMF input profiles. 
Each quantity uses a sigmoid baseline ($a, b, t_0, k$) and, where applicable,
Gaussian components ($A, \mu, \sigma$).}
\label{tab:fit_params}
\begin{tabular}{llccccccc}
\hline
Quantity & Function 
& $Q_{min}$ & $Q
_{max}$ & $t_0$ & $k\,(\times 10^{-3})$
& $A$ & $\mu$ & $\sigma$ \\
\hline

\multicolumn{9}{c}{\textbf{May superstorm} (\texttt{MagPIE} simulation start time: 2025-05-10 15:28)} \\
\hline

% ---- V ----
$V$ (km s$^{-1}$) & Sigmoid
& 444 & 678 & 5823 & 1.9
&--&--&--\\
\hline

% ---- Density ----
 & Sigmoid
& 8 & 23 & 5990 & 2.1
&--&--&--\\
$n\,(\mathrm{cm^{-3}})$ & Gaussian 1
&--&--&--& --
& -9.4 & 9641 & 1102 \\
 & Gaussian 2
&-- &-- &-- & --
& -7.5 & 12458 & 767 \\
\hline

% ---- Bz ----
 & Sigmoid
& 6 & -7 & 6255 & 2.9
&--&--&--\\
$B_z$ (nT) & Gaussian 1
& --&-- & --& --
& -22.3 & 9112 & 977 \\
& Gaussian 2
&-- &-- &-- & --
& -27.8 & 11454 & 694 \\
\hline

% ---- By ----
 & Sigmoid
& -3 & -25 & 7165 & 1.8
&--&--&--\\
$B_y$ (nT) & Gaussian 1
&-- &-- &-- & --
& -8.1 & 9232 & 160 \\
 & Gaussian 2
&-- &-- &-- & --
& 19.6 & 11127 & 464 \\
\hline

% ---- Bx ----
 & Sigmoid
& -1 & -7 & 5529 & 3.5
&--&--&--\\
$B_x$ (nT) & Gaussian 1
&-- &-- &-- & --
& -4.4 & 6918 & 343 \\
 & Gaussian 2
&-- &-- &-- & --
& -10.2 & 11178 & 572 \\
\hline

\multicolumn{9}{c}{\textbf{November storm} (\texttt{MagPIE} simulation start time: 2025-11-11 22:52)} \\
\hline

% ---- V ----
 & Sigmoid
& 732 & 498 & 4638 & -1.2
& -- & -- & -- \\
$V$ (km s$^{-1}$) & Gaussian 1 
& -- & -- & -- & -- 
& -75.3 & 3212 & 222 \\
 & Gaussian 2
& -- & -- & -- & -- 
& -71.6 & 11197 & 1200 \\
\hline

% ---- Density ----
 & Sigmoid
& 14 & 3 & 3625 & -5.1
& -- & -- & -- \\
$n\,(\mathrm{cm^{-3}})$ & Gaussian 1
& -- & -- & -- & --
& -10.0 & 9124 & 874 \\
 & Gaussian 2
& -- & -- & -- & --
& -13.8 & 15097 & 1902 \\
\hline

% ---- Bz ----
 & Sigmoid
& -35 & 1 & 4659 & -3.5
& -- & -- & -- \\
$B_z$ (nT) & Gaussian 1
& -- & -- & -- & --
& 6.1 & 8363 & 951 \\
& Gaussian 2
& -- & -- & -- & --
& 45.7 & 11996 & 1057 \\
\hline

% ---- By ----
 & Sigmoid
& 32 & -9 & 6103 & -2.9
& -- & -- & -- \\
$B_y$ (nT) & Gaussian 1
& -- & -- & -- & --
& -14.2 & 4716 & 333 \\
 & Gaussian 2
& -- & -- & -- & --
& 7.8 & 10440 & 376 \\
\hline

% ---- Bx ----
 & Sigmoid
& -16 & -2 & 5454 & -4.0
& -- & -- & -- \\
$B_x$ (nT) & Gaussian 1
& -- & -- & -- & --
& -19.2 & 10445 & 1103 \\
 & Gaussian 2
& -- & -- & -- & --
& 25.5 & 11459 & 937 \\
\hline

\end{tabular}
\end{table*}

\clearpage

\bibliography{Gannon}{}

@ARTICLE{goodman1995,
       author = {{Goodman}, Michael L.},
        title = "{A three-dimensional, iterative mapping procedure for the implementation of an ionosphere-magnetosphere anisotropic Ohm's law boundary condition in global magnetohydrodynamic simulations}",
      journal = {Annales Geophysicae},
         year = 1995,
        month = aug,
       volume = {13},
       number = {8},
        pages = {843-853},
          doi = {10.1007/s00585-995-0843-z},
       adsurl = {https://ui.adsabs.harvard.edu/abs/1995AnGeo..13..843G}
}

@Article{Mayank2023,
  author    = {Mayank, Prateek and Vaidya, Bhargav and Mishra, Wageesh and Chakrabarty, D.},
  journal   = {The Astrophysical Journal Supplement Series},
  title     = {SWASTi-CME: A Physics-based Model to Study Coronal Mass Ejection Evolution and Its Interaction with Solar Wind},
  year      = {2023},
  issn      = {1538-4365},
  month     = dec,
  number    = {1},
  pages     = {10},
  volume    = {270},
  doi       = {10.3847/1538-4365/ad08c7},
  publisher = {American Astronomical Society},
}

@Article{Mayank2022,
  author    = {Mayank, Prateek and Vaidya, Bhargav and Chakrabarty, D.},
  journal   = {The Astrophysical Journal Supplement Series},
  title     = {SWASTi-SW: Space Weather Adaptive Simulation Framework for Solar Wind and Its Relevance to the Aditya-L1 Mission},
  year      = {2022},
  issn      = {1538-4365},
  month     = sep,
  number    = {1},
  pages     = {23},
  volume    = {262},
  doi       = {10.3847/1538-4365/ac8551},
  publisher = {American Astronomical Society},
}

@Article{Stansby2020,
  author    = {Stansby, David and Yeates, Anthony and Badman, Samuel},
  journal   = {Journal of Open Source Software},
  title     = {pfsspy: A Python package for potential field source surface modelling},
  year      = {2020},
  issn      = {2475-9066},
  month     = oct,
  number    = {54},
  pages     = {2732},
  volume    = {5},
  doi       = {10.21105/joss.02732},
  publisher = {The Open Journal},
}

@Article{Altschuler1969,
  author    = {Altschuler, Martin D. and Newkirk, Gordon},
  journal   = {Solar Physics},
  title     = {Magnetic fields and the structure of the solar corona: I: Methods of calculating coronal fields},
  year      = {1969},
  issn      = {1573-093X},
  month     = sep,
  number    = {1},
  pages     = {131--149},
  volume    = {9},
  doi       = {10.1007/bf00145734},
  publisher = {Springer Science and Business Media LLC},
}

@Article{Mignone2007,
  author    = {Mignone, A. and Bodo, G. and Massaglia, S. and Matsakos, T. and Tesileanu, O. and Zanni, C. and Ferrari, A.},
  journal   = {The Astrophysical Journal Supplement Series},
  title     = {PLUTO: A Numerical Code for Computational Astrophysics},
  year      = {2007},
  issn      = {1538-4365},
  month     = may,
  number    = {1},
  pages     = {228--242},
  volume    = {170},
  doi       = {10.1086/513316},
  publisher = {American Astronomical Society},
}

@InProceedings{Arge2003,
  author    = {Arge, Charles N.},
  booktitle = {AIP Conference Proceedings},
  title     = {Improved Method for Specifying Solar Wind Speed Near the Sun},
  year      = {2003},
  pages     = {190--193},
  publisher = {AIP},
  volume    = {679},
  doi       = {10.1063/1.1618574},
  issn      = {0094-243X},
}

@ARTICLE{Mayank2025,
  author  = {Mayank, Prateek and J. Athalathil, Jithu and Nandy, Sirsha and Vaidya, Bhargav and Navanit, A. V. and Paul, Arghyadeep},
  title   = "{SWASTi: A physics-based modelling toolkit for space weather}",
  journal = {Journal of Astrophysics and Astronomy},
  year    = {2025},
  month   = {oct},
  volume  = {46},
  number  = {2},
  eid     = {80},
  pages   = {80},
  doi     = {10.1007/s12036-025-10107-2},
  adsurl  = {https://ui.adsabs.harvard.edu/abs/2025JApA...46...80M}
}

@ARTICLE{Janardhan2017,
       author = {{Janardhan}, P. and {Vadawale}, Santosh and {Bapat}, Bhas and {Subramanian}, K.~P. and {Chakrabarty}, D. and {Kumar}, Prashant and {Sarkar}, Aveek and {Srivastava}, Nandita and {Satheesh Thampi}, R. and {Yadav}, Vipin K. and {Dhanya}, M.~B. and {Nampoothiri}, Govind G. and {Abhishek}, J.~K. and {Bhardwaj}, Anil and {Subhalakshmi}, K.},
        title = "{Probing the heliosphere using in situ payloads on-board Aditya-L1}",
      journal = {Current Science},
         year = 2017,
        month = aug,
       volume = {113},
       number = {4},
        pages = {620},
          doi = {10.18520/cs/v113/i04/620-624},
       adsurl = {https://ui.adsabs.harvard.edu/abs/2017CSci..113..620J}
}

@ARTICLE{Goyal2018,
       author = {{Goyal}, S.~K. and {Kumar}, P. and {Janardhan}, P. and {Vadawale}, S.~V. and {Sarkar}, A. and {Shanmugam}, M. and {Subramanian}, K.~P. and {Bapat}, B. and {Chakrabarty}, D. and {Adhyaru}, P.~R. and {Patel}, A.~R. and {Banerjee}, S.~B. and {Shah}, Manan S. and {Tiwari}, Neeraj K. and {Adalja}, H.~L. and {Ladiya}, T. and {Dadhania}, M.~B. and {Sarda}, A. and {Hait}, A.~K. and {Chauhan}, M. and {Bhavsar}, R.~R.},
        title = "{Aditya Solarwind Particle EXperiment (ASPEX) onboard the Aditya-L1 mission}",
      journal = {\planss},
         year = 2018,
        month = nov,
       volume = {163},
        pages = {42-55},
          doi = {10.1016/j.pss.2018.04.008},
       adsurl = {https://ui.adsabs.harvard.edu/abs/2018P&SS..163...42G}
}

@ARTICLE{Yadav2025,
       author = {{Yadav}, Vipin K. and {Vijaya}, Y. and {Krishnam Prasad}, B. and {Srikar}, P.~T. and {Mahajan}, Monika and {Mallikarjun}, K.~V.~L.~N. and {Zamani}, Syeeda N. and {Satyanarayana Kumari}, B. and {Lohar}, K.~A. and {Kandpal}, M.~M. and {Narendra}, S. and {Rai}, Vijay S. and {Adoni}, Abhijit A. and {Veeresha}, D.~R. and {T.~S.}, Smaran and {Kalpana}, A. and {Srivastava}, Nandita and {Vichare}, Geeta},
        title = "{The Fluxgate Magnetometer (MAG) on Board Aditya-L1 Spacecraft}",
      journal = {\solphys},
         year = 2025,
        month = mar,
       volume = {300},
       number = {3},
          eid = {33},
        pages = {33},
          doi = {10.1007/s11207-025-02440-0},
archivePrefix = {arXiv},
       eprint = {2406.19757},
 primaryClass = {physics.space-ph},
       adsurl = {https://ui.adsabs.harvard.edu/abs/2025SoPh..300...33Y}
}

@ARTICLE{Shue1998,
       author = {{Shue}, J.-H. and {Song}, P. and {Russell}, C.~T. and {Steinberg}, J.~T. and {Chao}, J.~K. and {Zastenker}, G. and {Vaisberg}, O.~L. and {Kokubun}, S. and {Singer}, H.~J. and {Detman}, T.~R. and {Kawano}, H.},
        title = "{Magnetopause location under extreme solar wind conditions}",
      journal = {\jgr},
         year = 1998,
        month = aug,
       volume = {103},
       number = {A8},
        pages = {17691-17700},
          doi = {10.1029/98JA01103},
       adsurl = {https://ui.adsabs.harvard.edu/abs/1998JGR...10317691S}
}

@ARTICLE{keller2002,
       author = {{Keller}, Kristi A. and {Hesse}, Michael and {Kuznetsova}, Maria and {Rast{\"a}tter}, Lutz and {Moretto}, Therese and {Gombosi}, Tamas I. and {DeZeeuw}, Darren L.},
        title = "{Global MHD modeling of the impact of a solar wind pressure change}",
      journal = {Journal of Geophysical Research (Space Physics)},
         year = 2002,
        month = jul,
       volume = {107},
       number = {A7},
          eid = {1126},
        pages = {1126},
          doi = {10.1029/2001JA000060},
       adsurl = {https://ui.adsabs.harvard.edu/abs/2002JGRA..107.1126K}
}

@Article{Isavnin2016,
  author    = {Isavnin, A.},
  journal   = {The Astrophysical Journal},
  title     = {FRiED: A NOVEL THREE-DIMENSIONAL MODEL OF CORONAL MASS EJECTIONS},
  year      = {2016},
  issn      = {1538-4357},
  month     = dec,
  number    = {2},
  pages     = {267},
  volume    = {833},
  doi       = {10.3847/1538-4357/833/2/267},
  publisher = {American Astronomical Society},
}

@article{maharana_updates_2023,
	title = {Updates on the {FRi3D} {CME} model in {EUHFORIA}},
	url = {http://arxiv.org/abs/2310.11402},
	doi = {10.48550/arXiv.2310.11402},
	urldate = {2026-03-23},
	publisher = {arXiv},
	author = {Maharana, Anwesha and Plets, Karel and Isavnin, Alexey and Poedts, Stefaan},
	month = oct,
	year = {2023},
	note = {arXiv:2310.11402 [astro-ph]},
}

@ARTICLE{2024Gannon,
       author = {{Kwak}, Young-Sil and {Kim}, Jeong-Heon and {Kim}, Sujin and {Miyashita}, Yukinaga and {Yang}, Taeyong and {Park}, Sung-Hong and {Lim}, Eun-Kyung and {Jung}, Jongil and {Kam}, Hosik and {Lee}, Jaewook and {Lee}, Hwanhee and {Yoo}, Ji-Hyun and {Lee}, Haein and {Kwon}, Ryun-Young and {Seough}, Jungjoon and {Nam}, Uk-Won and {Lee}, Woo Kyoung and {Hong}, Junseok and {Sohn}, Jongdae and {Kwak}, Jaeyoung and {Kwak}, Hannah and {Kim}, Rok-Soon and {Kim}, Yeon-Han and {Cho}, Kyung-Suk and {Park}, Jaeheung and {Lee}, Jaejin and {Nguyen}, Hoang Ngoc Huy and {Talha}, Madeeha},
        title = "{Observational Overview of the May 2024 G5-Level Geomagnetic Storm: From Solar Eruptions to Terrestrial Consequences}",
      journal = {Journal of Astronomy and Space Sciences},
         year = 2024,
        month = sep,
       volume = {41},
       number = {3},
        pages = {171-194},
          doi = {10.5140/JASS.2024.41.3.171},
       adsurl = {https://ui.adsabs.harvard.edu/abs/2024JASS...41..171K}
}

@INPROCEEDINGS{Gannondbdt,
       author = {{Ngwira}, Chigomezyo Mudala and {Weygand}, James M. and {Nishimura}, Toshi},
        title = "{Investigating Geomagnetic Storm Responses During Solar Cycle 24-25}",
    booktitle = {AGU Fall Meeting Abstracts},
         year = 2024,
       series = {AGU Fall Meeting Abstracts},
       volume = {2024},
        month = dec,
          eid = {SM13C-2808},
        pages = {SM13C-2808},
       adsurl = {https://ui.adsabs.harvard.edu/abs/2024AGUFMSM13C2808N}
}

@ARTICLE{gieseler2023solarmach,
  author  = {{Gieseler}, Jan and {Dresing}, Nina and {Palmroos}, Christina and {Morosan}, Diana E. and {Asvestari}, Eleanna and {Yli-Laurila}, Antti and {Weiss}, Andreas J. and {Koski}, Maria and {Isavnin}, Arto and {Vainio}, Rami},
  title   = {Solar-MACH: an open-source tool to analyze solar and heliospheric events using spacecraft and planetary data},
  journal = {Frontiers in Astronomy and Space Sciences},
  year    = {2023},
  volume  = {9},
  eid     = {1058810},
  doi     = {10.3389/fspas.2022.1058810}
}

@ARTICLE{2025FlashdataGannon,
       author = {{Hayakawa}, Hisashi and {Ebihara}, Yusuke and {Mishev}, Alexander and {Koldobskiy}, Sergey and {Kusano}, Kanya and {Bechet}, Sabrina and {Yashiro}, Seiji and {Iwai}, Kazumasa and {Shinbori}, Atsuki and {Mursula}, Kalevi and {Miyake}, Fusa and {Shiota}, Daikou and {Silveira}, Marcos V.~D. and {Stuart}, Robert and {Oliveira}, Denny M. and {Akiyama}, Sachiko and {Ohnishi}, Kouji and {Ledvina}, Vincent and {Miyoshi}, Yoshizumi},
        title = "{The Solar and Geomagnetic Storms in 2024 May: A Flash Data Report}",
      journal = {\apj},
         year = 2025,
        month = jan,
       volume = {979},
       number = {1},
          eid = {49},
        pages = {49},
          doi = {10.3847/1538-4357/ad9335},
archivePrefix = {arXiv},
       eprint = {2407.07665},
 primaryClass = {astro-ph.SR},
       adsurl = {https://ui.adsabs.harvard.edu/abs/2025ApJ...979...49H}
}

@article{Yamazaki2024,
  title = {Assessment of Kp=9 Geomagnetic Storms Including the May 2024 "Gannon Storm"  Based on Version 3.0 Hpo Indices},
  url = {http://dx.doi.org/10.22541/essoar.171838396.68563140/v2},
  DOI = {10.22541/essoar.171838396.68563140/v2},
  publisher = {Wiley},
  author = {Yamazaki,  Yosuke and Matzka,  J\"{u}rgen and Silva,  Marcos Vinicius Siqueira da and Kervalishvili,  Guram N and Korte,  Monika and Rauberg,  Jan},
  year = {2024},
  month = aug ,
journal = {Geophysical Research Letters}
}

@article{Pulinets2025,
  title = {Ionospheric Response to the Geomagnetic Storm of November 12-14,  2025,  Based on Multiparameter Analysis of Data from the LAERT Topside Sounder},
  url = {http://dx.doi.org/10.20944/preprints202512.2625.v1},
  DOI = {10.20944/preprints202512.2625.v1},
  publisher = {MDPI AG},
  author = {Pulinets,  Sergey and Kotonaeva,  Nadezhda and Depuev,  Victor and Tsybulya,  Konstantin},
  year = {2025},
  month = dec 
}

@article{Brenner2025,
  title = {May 10,  2024 Gannon Storm: Connecting Energy Flux with Field Aligned Currents and Cross Polar Cap Potential},
  url = {http://dx.doi.org/10.22541/essoar.176126728.82075575/v1},
  DOI = {10.22541/essoar.176126728.82075575/v1},
  publisher = {Wiley},
  author = {Brenner,  Austin and Pulkkinen,  Tuija I. and Sabbas,  Eliah F. M. T. São and Sibeck,  David Gary and Welling,  Daniel T and Ridley,  Aaron J. and Valluri,  Sai Gowtam and Hairston,  Marc R.},
  year = {2025},
  month = oct 
}

@ARTICLE{2012SWMForiginal,
       author = {{T{\'o}th}, G{\'a}bor and {van der Holst}, Bart and {Sokolov}, Igor V. and {De Zeeuw}, Darren L. and {Gombosi}, Tamas I. and {Fang}, Fang and {Manchester}, Ward B. and {Meng}, Xing and {Najib}, Dalal and {Powell}, Kenneth G. and {Stout}, Quentin F. and {Glocer}, Alex and {Ma}, Ying-Juan and {Opher}, Merav},
        title = "{Adaptive numerical algorithms in space weather modeling}",
      journal = {Journal of Computational Physics},
         year = 2012,
        month = feb,
       volume = {231},
       number = {3},
        pages = {870-903},
          doi = {10.1016/j.jcp.2011.02.006},
       adsurl = {https://ui.adsabs.harvard.edu/abs/2012JCoPh.231..870T}
}

@article{Grandin2024citizen,
  title = {The Gannon Storm: citizen science observations during the geomagnetic superstorm of 10 May 2024},
  volume = {7},
  ISSN = {2569-7110},
  url = {http://dx.doi.org/10.5194/gc-7-297-2024},
  DOI = {10.5194/gc-7-297-2024},
  number = {4},
  journal = {Geoscience Communication},
  publisher = {Copernicus GmbH},
  author = {Grandin,  Maxime and Bruus,  Emma and Ledvina,  Vincent E. and Partamies,  Noora and Barthelemy,  Mathieu and Martinis,  Carlos and Dayton-Oxland,  Rowan and Gallardo-Lacourt,  Bea and Nishimura,  Yukitoshi and Herlingshaw,  Katie and Thomas,  Neethal and Karvinen,  Eero and Lach,  Donna and Spijkers,  Marjan and Bergstrand,  Calle},
  year = {2024},
  month = dec,
  pages = {297–316}
}

@ARTICLE{2025GroundmagGannon,
       author = {{De Michelis}, Paola and {Consolini}, Giuseppe},
        title = "{Unveiling the Gannon Storm: How Ground-Based Magnetometers Mapped Its Global Impact}",
      journal = {Space Weather},
         year = 2025,
        month = jun,
       volume = {23},
       number = {6},
          eid = {e2025SW004350},
        pages = {e2025SW004350},
          doi = {10.1029/2025SW004350},
       adsurl = {https://ui.adsabs.harvard.edu/abs/2025SpWea..2304350D}
}

@ARTICLE{2025MergeCME,
       author = {{Thampi}, Smitha V. and {Bhaskar}, Ankush and {Mayank}, Prateek and {Vaidya}, Bhargav and {Venugopal}, Indu},
        title = "{Simulating the Arrival of Multiple Coronal Mass Ejections That Triggered the Gannon Superstorm on 2024 May 10}",
      journal = {\apj},
         year = 2025,
        month = mar,
       volume = {981},
       number = {1},
          eid = {76},
        pages = {76},
          doi = {10.3847/1538-4357/ada93c},
archivePrefix = {arXiv},
       eprint = {2411.08612},
 primaryClass = {physics.space-ph},
       adsurl = {https://ui.adsabs.harvard.edu/abs/2025ApJ...981...76T}
}

@article{Zhang2019,
  title = {GAMERA: A Three-dimensional Finite-volume MHD Solver for Non-orthogonal Curvilinear Geometries},
  volume = {244},
  ISSN = {1538-4365},
  url = {http://dx.doi.org/10.3847/1538-4365/ab3a4c},
  DOI = {10.3847/1538-4365/ab3a4c},
  number = {1},
  journal = {The Astrophysical Journal Supplement Series},
  publisher = {American Astronomical Society},
  author = {Zhang,  Binzheng and Sorathia,  Kareem A. and Lyon,  John G. and Merkin,  Viacheslav G. and Garretson,  Jeffrey S. and Wiltberger,  Michael},
  year = {2019},
  month = sep,
  pages = {20}
}

@article{Sorathia2020,
  title = {Ballooning‐Interchange Instability in the Near‐Earth Plasma Sheet and Auroral Beads: Global Magnetospheric Modeling at the Limit of the MHD Approximation},
  volume = {47},
  ISSN = {1944-8007},
  url = {http://dx.doi.org/10.1029/2020GL088227},
  DOI = {10.1029/2020gl088227},
  number = {14},
  journal = {Geophysical Research Letters},
  publisher = {American Geophysical Union (AGU)},
  author = {Sorathia,  K. A. and Merkin,  V. G. and Panov,  E. V. and Zhang,  B. and Lyon,  J. G. and Garretson,  J. and Ukhorskiy,  A. Y. and Ohtani,  S. and Sitnov,  M. and Wiltberger,  M.},
  year = {2020},
  month = jul 
}

@article{Merkin2010,
  title = {Effects of the low‐latitude ionospheric boundary condition on the global magnetosphere},
  volume = {115},
  ISSN = {0148-0227},
  url = {http://dx.doi.org/10.1029/2010JA015461},
  DOI = {10.1029/2010ja015461},
  number = {A10},
  journal = {Journal of Geophysical Research: Space Physics},
  publisher = {American Geophysical Union (AGU)},
  author = {Merkin,  V. G. and Lyon,  J. G.},
  year = {2010},
  month = oct 
}

@misc{Qian2014,
  title = {The NCAR TIE‐GCM: A Community Model of the Coupled Thermosphere/Ionosphere System},
  ISBN = {9781118704417},
  ISSN = {2328-8779},
  url = {http://dx.doi.org/10.1002/9781118704417.ch7},
  DOI = {10.1002/9781118704417.ch7},
  journal = {Modeling the Ionosphere–Thermosphere System},
  publisher = {Wiley},
  author = {Qian,  Liying and Burns,  Alan G. and Emery,  Barbara A. and Foster,  Benjamin and Lu,  Gang and Maute,  Astrid and Richmond,  Arthur D. and Roble,  Raymond G. and Solomon,  Stanley C. and Wang,  Wenbin},
  year = {2014},
  month = feb,
  pages = {73–83}
}

@article{Sorathia2023,
  title = {Multiscale Magnetosphere‐Ionosphere Coupling During Stormtime: A Case Study of the Dawnside Current Wedge},
  volume = {128},
  ISSN = {2169-9402},
  url = {http://dx.doi.org/10.1029/2023JA031594},
  DOI = {10.1029/2023ja031594},
  number = {11},
  journal = {Journal of Geophysical Research: Space Physics},
  publisher = {American Geophysical Union (AGU)},
  author = {Sorathia,  K. A. and Michael,  A. and Merkin,  V. G. and Ohtani,  S. and Keesee,  A. M. and Sciola,  A. and Lin,  D. and Garretson,  J. and Ukhorskiy,  A. Y. and Bao,  S. and Roedig,  C. B. and Pulkkinen,  A.},
  year = {2023},
  month = oct 
}

@article{Oliveira2025,
  title = {Editorial: Impacts of the extreme Gannon geomagnetic storm of May 2024 throughout the magnetosphere-ionosphere-thermosphere system},
  volume = {12},
  ISSN = {2296-987X},
  url = {http://dx.doi.org/10.3389/fspas.2025.1742847},
  DOI = {10.3389/fspas.2025.1742847},
  journal = {Frontiers in Astronomy and Space Sciences},
  publisher = {Frontiers Media SA},
  author = {Oliveira,  Denny M. and Piersanti,  Mirko and Walach,  Maria-Theresia and Alves,  Livia R. and Tobiska,  W. Kent and Blanco-Cano,  Xochitl and Nykyri,  Katariina},
  year = {2025},
  month = dec 
}

@ARTICLE{Vrsnak2013,
       author = {{Vr{\v{s}}nak}, B. and {{\v{Z}}ic}, T. and {Vrbanec}, D. and {Temmer}, M. and {Rollett}, T. and {M{\"o}stl}, C. and {Veronig}, A. and {{\v{C}}alogovi{\'c}}, J. and {Dumbovi{\'c}}, M. and {Luli{\'c}}, S. and {Moon}, Y.-J. and {Shanmugaraju}, A.},
        title = "{Propagation of Interplanetary Coronal Mass Ejections: The Drag-Based Model}",
      journal = {\solphys},
         year = 2013,
        month = jul,
       volume = {285},
       number = {1-2},
        pages = {295-315},
          doi = {10.1007/s11207-012-0035-4},
       adsurl = {https://ui.adsabs.harvard.edu/abs/2013SoPh..285..295V}
}

@ARTICLE{Cargill2004,
       author = {{Cargill}, Peter J.},
        title = "{On the Aerodynamic Drag Force Acting on Interplanetary Coronal Mass Ejections}",
      journal = {\solphys},
         year = 2004,
        month = may,
       volume = {221},
       number = {1},
        pages = {135-149},
          doi = {10.1023/B:SOLA.0000033366.10725.a2},
       adsurl = {https://ui.adsabs.harvard.edu/abs/2004SoPh..221..135C}
}

@Article{Hayakawa2024,
  author        = {Hayakawa, Hisashi and Ebihara, Yusuke and Mishev, Alexander and Koldobskiy, Sergey and Kusano, Kanya and Bechet, Sabrina and Yashiro, Seiji and Iwai, Kazumasa and Shinbori, Atsuki and Mursula, Kalevi and Miyake, Fusa and Shiota, Daikou and Silveira, Marcos V. D. and Stuart, Robert and Oliveira, Denny M. and Akiyama, Sachiko and Ohnishi, Kouji and Ledvina, Vincent and Miyoshi, Yoshizumi},
  journal       = {The Astrophysical Journal, 2024},
  title         = {The Solar and Geomagnetic Storms in May 2024: A Flash Data Report},
  year          = {2024},
  month         = jul,
  archiveprefix = {arXiv},
  copyright     = {arXiv.org perpetual, non-exclusive license},
  doi           = {10.3847/1538-4357/ad9335},
  eprint        = {2407.07665},
  primaryclass  = {astro-ph.SR},
  publisher     = {arXiv},
}

@article{fu2025dipolarization,
  title={On the dipolarization front and magnetopause: 1. Comparison and implications},
  author={Fu, WD and Fu, HS and Cao, JB and Wang, C and Han, D-S and Yu, Y and Wang, Z and Toledo-Redondo, S and Hwang, K-J and Nakamura, R},
  journal={Journal of Geophysical Research: Space Physics},
  volume={130},
  number={8},
  pages={e2024JA033633},
  year={2025},
  publisher={Wiley Online Library}
}

@article{Sirsha2026,
author = {Nandy, Sirsha and Vaidya, Bhargav and Paul, Arghyadeep and Rout, Diptiranjan and Chakrabarty, Dibyendu and Strugarek, Antoine},
title = {Magnetosphere–Ionosphere Coupling Driven by Solar Wind Density Pulse Under Northward IMF Bz: Role of IMF By},
journal = {Journal of Geophysical Research: Space Physics},
volume = {131},
number = {4},
pages = {e2025JA034845},
doi = {https://doi.org/10.1029/2025JA034845},
url = {https://agupubs.onlinelibrary.wiley.com/doi/abs/10.1029/2025JA034845},
eprint = {https://agupubs.onlinelibrary.wiley.com/doi/pdf/10.1029/2025JA034845},
note = {e2025JA034845 2025JA034845},
year = {2026}
}

@article{koikkalainen2025mapping,
  title={Mapping transition region flows to the ionosphere in a global hybrid-Vlasov simulation},
  author={Koikkalainen, Venla and Grandin, Maxime and Kilpua, Emilia and Workayehu, Abiyot and Zaitsev, Ivan and Juusola, Liisa and Tao, Shi and Alho, Markku and P{\"a}nk{\"a}l{\"a}inen, Lauri and Cozzani, Giulia and others},
  journal={EGUsphere},
  volume={2025},
  pages={1--24},
  year={2025},
  publisher={Copernicus Publications G{\"o}ttingen, Germany}
}

@misc{NASAEO2024Powerful,
  author = {{NASA Earth Observatory}},
  title  = {A Powerful Geomagnetic Storm Brings Spectacular Auroras},
  year   = {2024},
  month  = may,
  url    = {https://earthobservatory.nasa.gov/images/152815/a-powerful-geomagnetic-storm-brings-spectacular-auroras},
  note   = {Accessed: 2026-06-21}
}

@misc{USGS2024MayStormDst,
  author = {{U.S. Geological Survey}},
  title  = {May 10, 2024 Magnetic Disturbance (Dst = -351 nT)},
  year   = {2024},
  month  = may,
  url    = {https://www.usgs.gov/programs/geomagnetism/science/may-10-2024-magnetic-disturbance},
  note   = {Accessed: 2026-06-21}
}

@article{Elvidge2025May2024Probability,
  author  = {Elvidge, Sean and et al.},
  title   = {The probability of the extreme space weather event in May 2024},
  journal = {Space Weather},
  year    = {2025},
  doi     = {10.1029/2024SW004113},
  note    = {e2024SW004113}
}

@article{Clilverd2024SciRepSeismometers,
  author  = {Clilverd, Mark A. and et al.},
  title   = {Magnetic field changes during the May 2024 extreme geomagnetic storm inferred from seismometers},
  journal = {Scientific Reports},
  year    = {2024},
  doi     = {10.1038/s41598-024-81079-6}
}

@misc{USGS2025SevereNovStorm,
  author = {{U.S. Geological Survey}},
  title  = {Severe Magnetic Storm: November 11, 2025},
  year   = {2025},
  month  = nov,
  url    = {https://www.usgs.gov/programs/geomagnetism/science/severe-magnetic-storm-november-11-2025},
  note   = {Accessed: 2026-06-21}
}

@misc{NOAASWPC2025G4WatchNov,
  author = {{NOAA Space Weather Prediction Center}},
  title  = {G4 (Severe) geomagnetic storm watch and warnings for November 2025 event},
  year   = {2025},
  month  = nov,
  url    = {https://www.swpc.noaa.gov/news/g4-severe-geomagnetic-storm-watch-issued-november-2025},
  note   = {Accessed: 2026-06-21}
}

@misc{ESA2025LessonsNovStorm,
  author = {{European Space Agency}},
  title  = {Lessons from the November 2025 geomagnetic storm},
  year   = {2025},
  month  = nov,
  url    = {https://www.esa.int/Space_Safety/Space_Weather/Lessons_from_the_November_2025_geomagnetic_storm},
  note   = {Accessed: 2026-06-21}
}

@article{parashar2026evidence,
  title={Evidence for In Situ Particle Energization during the 2024 May Event Based on the ASPEX Instrument on Board Aditya-L1},
  author={Parashar, Shivam and Chakrabarty, Dibyendu and Kumar, Prashant and Kumar, Abhishek and Bapat, Bhas and Sarkar, Aveek and Janardhan, P and Bhardwaj, Anil and Vadawale, Santosh V and Shah, Manan S and others},
  journal={The Astrophysical Journal Letters},
  volume={996},
  number={2},
  pages={L36},
  year={2026},
  publisher={The American Astronomical Society}
}

@article{TulasiRam2024MayStorm,
  author  = {Tulasi Ram, S. and Chakraborty, S. and Chakrabarty, D. and Chakraborty, A. and Girish, T. E. and Kumar, S. and Dashora, N. and Veenadhari, B. and Bhaskar, A. and Deshpande, K. and others},
  title   = {Unraveling the Dynamics of the May 2024 Superstorm: Insights Into Solar Wind-Magnetosphere-Ionosphere Interactions},
  journal = {Space Weather},
  year    = {2024},
  doi     = {10.1029/2024SW004126},
  note    = {e2024SW004126}
}

@article{Weiler2025SubL1,
  author  = {Weiler, Michael and et al.},
  title   = {The May 2024 Extreme Space Weather Event Observed by the Sub-L1 Solar Wind Monitor (SWFO-L1)},
  journal = {Space Weather},
  year    = {2025},
  doi     = {10.1029/2024SW004260},
  note    = {e2024SW004260}
}

@inproceedings{khuntia2025investigating,
  title={Investigating the Thermodynamics of CMEs and Insights From the Successive CMEs Driving the 11 May 2024 Great Geomagnetic Storm},
  author={Khuntia, Soumyaranjan and Mishra, Wageesh and Wang, Yuming and Mishra, Sudheer K and Zhang, Jie and Lyu, Shaoyu and Nieves-Chinchilla, Teresa and Agarwal, Anjali},
  booktitle={43rd meeting of the Astronomical Society of India (ASI},
  pages={P29},
  year={2025}
}

@inproceedings{bhanu2024modeling,
  title={Modeling the Earth's Magnetosphere During the Extreme Geomagnetic Storm of 10 May 2024},
  author={Bhanu, Remya and Dimri, AP and Kang, Suk-Bin and Fok, Mei-Ching Hannah},
  booktitle={AGU Fall Meeting Abstracts},
  volume={2024},
  pages={SM11A--03},
  year={2024}
}

@article{Pandya2019VanAllen,
  author  = {Pandya, Megha and et al.},
  title   = {Variation of Radiation Belt Electron Flux During CME- and CIR-Driven Geomagnetic Storms: Van Allen Probes Observations},
  journal = {Journal of Geophysical Research: Space Physics},
  year    = {2019},
  volume  = {124},
  pages   = {6524--6540},
  doi     = {10.1029/2019JA026771}
}

@article{AdityaL1MAG2024FirstResults,
  author  = {Sharma, Kshitij and et al.},
  title   = {First Results of the Magnetometer (MAG) Payload onboard Aditya-L1 Spacecraft},
  journal = {arXiv e-prints},
  year    = {2024},
  eprint  = {2406.19757},
  archivePrefix = {arXiv},
  primaryClass = {physics.space-ph}
}

@article{CIRBE2025NewBelts,
  author  = {Li, Xinlin and et al.},
  title   = {A New Electron and Proton Radiation Belt Identified by CIRBE/REPTile-2 Measurements After the Magnetic Super Storm of 10 May 2024},
  journal = {Journal of Geophysical Research: Space Physics},
  year    = {2025},
  doi     = {10.1029/2024JA033504}
}

@article{Ficklin2026CALET,
  author  = {Ficklin, Darian L. and et al.},
  title   = {Effects of the May 2024 Solar Storm on the Earth's Radiation Belts Observed by CALET on the International Space Station},
  journal = {arXiv e-prints},
  year    = {2026},
  eprint  = {2602.03990},
  archivePrefix = {arXiv},
  primaryClass = {physics.space-ph}
}

@article{Venugopal2025Superfountain,
  author  = {Venugopal, Indu and et al.},
  title   = {Effects of the 2024 May superstorm on the ionospheric equatorial plasma fountain},
  journal = {Scientific Reports},
  year    = {2025},
  doi     = {10.1038/s41598-025-08843-0}
}

@article{Zakharenkova2025IonoAnom,
  author  = {Zakharenkova, Irina and et al.},
  title   = {Ionospheric disturbances during the May 2024 G5 geomagnetic storm observed by GNSS and LEO missions},
  journal = {Space Weather},
  year    = {2025},
  doi     = {10.1029/2024SW004245}
}

@article{Clilverd2025GIC,
  author  = {Clilverd, Mark A. and et al.},
  title   = {Geomagnetically induced currents during the May 2024 geomagnetic superstorm},
  journal = {Space Weather},
  year    = {2025},
  doi     = {10.1029/2024SW004235}
}

@article{MacManus2025NZGrid,
  author  = {MacManus, Deirdre H. and et al.},
  title   = {Operational mitigation of geomagnetically induced currents in the New Zealand power system during the May 2024 storm},
  journal = {Space Weather},
  year    = {2025},
  doi     = {10.1029/2025SW004388}
}

@article{Wilkerson2026GIC,
  author  = {Wilkerson, Thomas D. and et al.},
  title   = {Geomagnetically induced currents in the United States during the May 2024 G5 storm: Measurements and modeling},
  journal = {Space Weather},
  year    = {2026},
  doi     = {10.1029/2025SW004758}
}

@article{Ranjan2024Overcooling,
  author  = {Ranjan, Rahul and et al.},
  title   = {Potential overcooling in the thermosphere during the May 2024 geomagnetic storm},
  journal = {Journal of Geophysical Research: Space Physics},
  year    = {2024},
  doi     = {10.1029/2024JA033148}
}

@article{Mlynczak2024TIRCooling,
  author  = {Mlynczak, Martin G. and et al.},
  title   = {Infrared cooling of the atmosphere from intense solar storms in May 2024},
  journal = {Geophysical Research Letters},
  year    = {2024},
  doi     = {10.1029/2024GL110701}
}

@article{Evans2024ThermoResponse,
  author  = {Evans, John S. and et al.},
  title   = {May 2024 geomagnetic storm response in thermospheric composition and density observed by GOLD},
  journal = {Geophysical Research Letters},
  year    = {2024},
  doi     = {10.1029/2024GL110506}
}

@article{chakrabarty2005evidence,
  title={Evidence for the interplanetary electric field effect on the OI 630.0 nm airglow over low latitude},
  author={Chakrabarty, D and Sekar, R and Narayanan, R and Devasia, CV and Pathan, BM},
  journal={Journal of Geophysical Research: Space Physics},
  volume={110},
  number={A11},
  year={2005},
  publisher={Wiley Online Library}
}

@techreport{schatten1971current,
  title={Current sheet magnetic model for the solar corona},
  author={Schatten, Kenneth H},
  year={1971}
}

@article{pomoell2018euhforia,
  title={EUHFORIA: European heliospheric forecasting information asset},
  author={Pomoell, Jens and Poedts, Stefaan},
  journal={Journal of Space Weather and Space Climate},
  volume={8},
  pages={A35},
  year={2018},
  publisher={EDP sciences}
}
\bibliographystyle{aasjournalv7}

\end{document}